# Current-controlled task-adaptive reservoir computing with topological magnetic soliton spring oscillators

**Shizhu Qiao**[1], **Liang Wang**[1], **Le Yang**[1], **Wenjia Yang**[1], **Yufeng Tian**[2], **Lihui Bai**[2], **Shishen Yan**[2]

[1] Department of Physics and Electronic Engineering, Jinzhong University, Jinzhong, China
[2] School of Physics, State Key Laboratory of Crystal Materials, Shandong University, Jinan, China

**Corresponding authors** Shizhu Qiao (qiaosz@jzxy.edu.cn) · Shishen Yan (shishenyan@sdu.edu.cn)

## Abstract

Task-adaptive physical reservoir computing seeks to configure nonlinear transformation and fading memory for different computational demands. Here, we investigate current-controlled task adaptation in topological magnetic soliton spring oscillators using micromagnetic simulations at 0 and 300 K. Current amplitude and frequency select distinct skyrmion and domain-wall spring oscillation branches. A reduced Thiele model reproduces the amplitude switches of the skyrmion oscillator but exposes the limitations of a single-coordinate description for deformable domain walls. Frequency scans relate these responses to complementary nonlinearity (NL), linear memory capacity (LMC) and parity-check capacity (PCC) diagnostics and to three benchmark tasks using strictly linear readouts. At 0 K, regular low-frequency, large-amplitude motion favors sine-to-square conversion, including under added state noise. However, large excursions alone do not ensure accurate conversion. Comparing three nonlinearity estimators distinguishes phase-coherent distortion from linearly unexplained response. In contrast, Mackey–Glass (MG) prediction and tenth-order nonlinear autoregressive moving-average (NARMA10) emulation favor higher frequencies. At 300 K, the confined domain-wall configuration supports MG prediction and NARMA10 emulation near 7 GHz, although thermal variability limits single-acquisition accuracy. At 7.3 GHz, averaging 256 independent thermal state realizations yields mean-squared errors of $6.5 \times 10^{-4}$ for Mackey–Glass prediction and $3.73 \times 10^{-3}$ for NARMA10, respectively. These results connect current-selected soliton dynamics to computational resources and task performance, supporting current-controlled adaptation to different computational demands at room temperature.

# 1 Introduction

Physical reservoir computing (PRC) exploits the nonlinear, history-dependent responses of physical systems to process temporal signals while training only a readout [1, 2]. This approach reduces the number of trainable parameters and offers opportunities for efficient hardware processing [2, 3]. PRC has been implemented in magnetic systems [4–6], ferroelectric devices [7, 8], photonic systems [9–11], transistor-based devices [12, 13], and microelectromechanical resonators [14], as well as water-wave media, from early bucket-based computing [15] to recent autonomous robotic control [16]. Nonlinear transformation and fading memory accessible to a linear readout are key computational resources of PRC [17, 18]. These resources can be adjusted through material-state selection [5, 6], electrical or optical bias [12, 13], and feedback or interconnection design [10, 11, 19]. Their relative importance varies across tasks, motivating task-adaptive PRC that configures the reservoir to meet different task requirements [6].

Lee et al. used temperature and magnetic field to select chiral-magnet phases and quantified their nonlinearity, memory capacity and complexity, linking these metrics to distinct advantages in forecasting and waveform transformation [6]. Stenning et al. drove collective switching in nanomagnetic arrays with magnetic-field loops and used virtual series and parallel interconnections to tailor memory and nonlinearity for prediction and transformation tasks [19]. Vidamour et al. configured the input-output architecture of a magnetic-nanoring reservoir to address the different requirements of waveform transformation, speech classification and temporal emulation [20]. In a photonic reservoir, Aadhi et al. used voltage-controlled amplifier gain and loop attenuation to accommodate the nonlinear and temporal demands of delayed parity tasks of different orders [10]. Guo et al. adapted a MEMS reservoir to speech classification and NARMA10 emulation through changes to sampling and digital processing in addition to electrical tuning; digital delay and feature concatenation supplied the longer memory needed for NARMA10 [14].

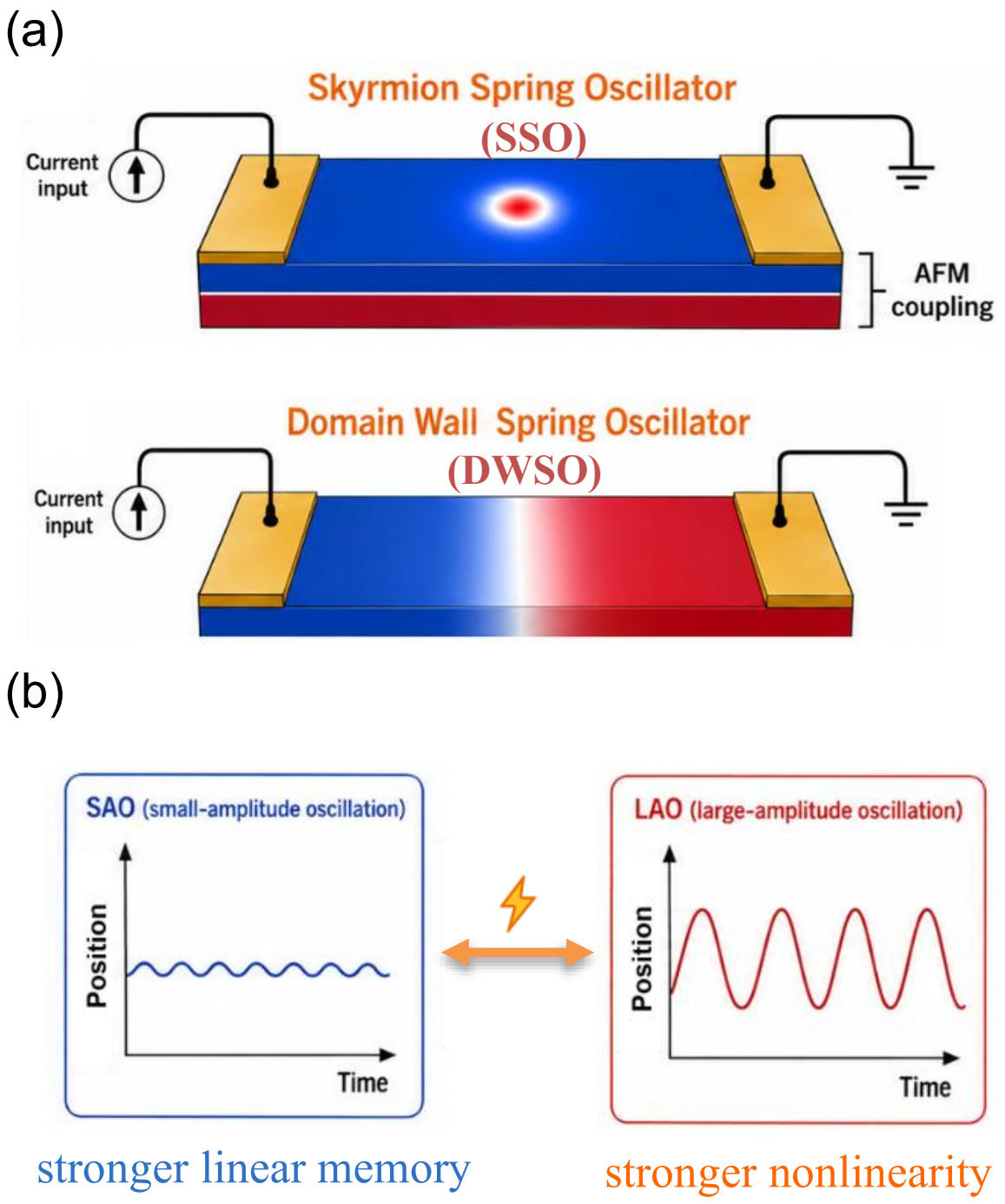

**Fig. 1** Current-driven magnetic soliton spring oscillators and computational response selection. (a) Schematics of the skyrmion spring oscillator (SSO) and domain-wall spring oscillator (DWSO). (b) Schematic small-amplitude oscillation (SAO) and large-amplitude oscillation (LAO) responses accessible through current-drive selection. The labels indicate stronger delayed linear reconstruction at higher frequencies and stronger nonlinear transformation in regular low-frequency motion

Electrical control can reconfigure reservoir dynamics without using temperature, magnetic field or illumination as additional tuning parameters, while keeping the material and geometry fixed. One route to electrical task adaptation uses gate voltage or read bias to tune relaxation or decay times in transistor and memristor reservoirs [13, 21, 22]. Numerical studies of driven spin and mechanical reservoirs have also explored input-controlled changes in dynamical regime and computational behavior [23–26]. Wu et al. tuned the ac drive amplitude of a spin-torque oscillator to alter its dynamical regimes and information-processing-capacity profile, with corresponding changes in short-term-memory and parity-check performance [27]. These precedents motivate examining oscillation-branch selection alongside time-scale matching. A systematic assessment should relate the selected motion to complementary measures of nonlinear transformation, linear memory and nonlinear processing of input history, and test how these resource profiles support tasks with different demands under thermal fluctuations.

Topological magnetic soliton spring oscillators (TMSSOs) provide current-driven collective motion confined by soliton-boundary interactions [28]. Here, the term “topological magnetic soliton” refers to the real-space topological charge or winding of the magnetic texture [29], distinct from electronic band topology [30]. Previous work established bistable oscillation branches, hysteresis and current-controlled switching associated with limit-cycle bifurcations [31]. These features make TMSSOs promising candidates for current-controlled task-adaptive reservoir computing. Here, we investigate current-controlled task-adaptive operation of a skyrmion spring oscillator (SSO) and a domain-wall spring oscillator (DWSO) using micromagnetic simulations at 0 K and 300 K (Fig. 1(a)). A reduced inertial Thiele model connects the 0 K branch selection to nonlinear boundary confinement and tests the limits of a single-coordinate description. We characterize their oscillation branches and assess the associated computational resources using nonlinearity (NL), linear memory capacity (LMC), and parity-check capacity (PCC) as complementary diagnostics [17, 18]. These measures characterize departures from a linear input-response relation, reconstruction of delayed inputs, and nonlinear processing of binary input history, respectively [17, 18, 32]. Within prescribed device configurations, we relate these branch-associated resource profiles to performance in sine-to-square conversion, Mackey–Glass (MG) prediction and NARMA10 emulation. At 0 K, regular low-frequency motion with high NL favors waveform conversion, whereas MG and NARMA10, which require both nonlinear processing and memory, favor higher frequencies (Fig. 1(b)). At 300 K, we evaluate frequency-dependent resource and task-performance profiles and quantify the accuracy gained by averaging independent thermal realizations. These results clarify how current-selected soliton motion shapes nonlinear transformation and input-history processing to support different task demands, and identify the operating windows and acquisition requirements that make these responses computationally useful under thermal fluctuations.

# 2 Drive-controlled resource reconfiguration at 0 K

## 2.1 Thiele description of drive-selected oscillation dynamics

To examine how boundary confinement shapes the driven motion at 0 K (Fig. 2), we use a reduced, inertial Thiele description of the longitudinal soliton-center displacement $q$. The magnetic texture is represented by one coordinate, while the response of the eliminated degrees of freedom is approximated by an effective inertia and a constant damping rate. For a sinusoidal current $j(t) = j_0 \sin(\omega t)$, the mass-normalized equation is

$$\ddot{q} + \Gamma \dot{q} + R(q) = F_0 \sin(\omega t), \tag{1}$$

where $\omega = 2\pi f$, $\Gamma$ is the effective damping rate, and $R(q)$ is the restoring force per effective mass. The driving amplitude is $F_0 = \Gamma(\xi/\alpha)u_0$, with $u_0 = P\mu_{\mathrm{B}}j_0/[eM_{\mathrm{s}}(1 + \xi^2)]$, $\alpha$ the Gilbert damping parameter, $\xi$ the nonadiabatic torque coefficient, $P$ the spin polarization, $\mu_{\mathrm{B}}$ the Bohr magneton, $e$ the positive elementary charge, and $M_{\mathrm{s}}$ the saturation magnetization. We use $\alpha = 0.005$, $\xi = 0.2$, $P = 0.6$ and $M_{\mathrm{s}} = 5.8 \times 10^5$ A $m^{-1}$. The inertial, dissipative and restoring terms describe acceleration, energy loss and boundary confinement, respectively. This single-coordinate model describes soliton translation while leaving internal deformation of the magnetic texture unresolved.

The restoring term is determined separately. We first prepare a displaced soliton in a micromagnetic simulation and release it with current, Gilbert damping and temperature set to zero. A Fourier representation of the saved center trajectory provides its analytic second derivative (Online Resource 1, Sect. S1.1; Figs. 3(c) and 3(d)). For the SSO, the resulting odd restoring-law fit is

$$R_{\mathrm{SSO}}(q) = 16.993z + 1030.223z^3 - 2158.062z^5 + 8796.716z^7, \tag{2}$$

where $z = q/(39.846\ \text{nm})$ and $R$ is expressed in nm $\text{ns}^{-2}$. Among the tested odd polynomials, the seventh-order form is the lowest order giving a relative root-mean-square residual below 1% while retaining nonnegative stiffness over the fitted displacement interval.

For the DWSO, the raw trajectory-conditioned release acceleration changes sign in the central region (Fig. 3(d)), so it cannot be interpreted directly as a positive-stiffness restoring law for a rigid wall coordinate. We therefore prescribe a smooth central correction while retaining the release-derived outer curve:

$$R_{\text{DWSO}}(q) = \begin{cases} R_c s \exp[b(s^2 - 1)], & |q| < r_c, \\ \text{sgn}(q) R_{\text{out}}(|q|), & |q| \geq r_c. \end{cases} \tag{3}$$

Here $s = q/r_{\text{c}}$, $r_{\text{c}} = 30$ nm, and $R_{\text{out}}$ is a shape-preserving cubic interpolation of the unchanged outer release branch. Matching both the value and first derivative at $r_{\text{c}}$ gives $R_{\text{c}} = 696.608$ nm $\text{ns}^{-2}$ and $b = 4.182$, corresponding to a positive central stiffness. The prescribed restoring-force relation in the central region is an imposed auxiliary approximation, not a recovered micromagnetic force or a modification of the raw release data.

With each restoring law fixed, only $\Gamma$ is calibrated against one small-amplitude micromagnetic point: $A = 3.878$ nm at $f = 1.5$ GHz and $j_0 = 1.0 \times 10^{11}$ A $\text{m}^{-2}$ for the SSO, and $A = 2.749$ nm at $f = 2.0$ GHz and $j_0 = 4.0 \times 10^{11}$ A $\text{m}^{-2}$ for the DWSO. These anchors give $\Gamma_{\text{SSO}} = 1.505\ \text{ns}^{-1}$ and $\Gamma_{\text{DWSO}} = 0.471\ \text{ns}^{-1}$; no transition point is used for calibration. Each trajectory starts independently from $q = \dot{q} = 0$. The curves in Fig. 2 discard 1000 drive cycles, then retain 50 cycles at 400 samples per cycle. Numerical details are given in Online Resource 1, Sect. S1.2.

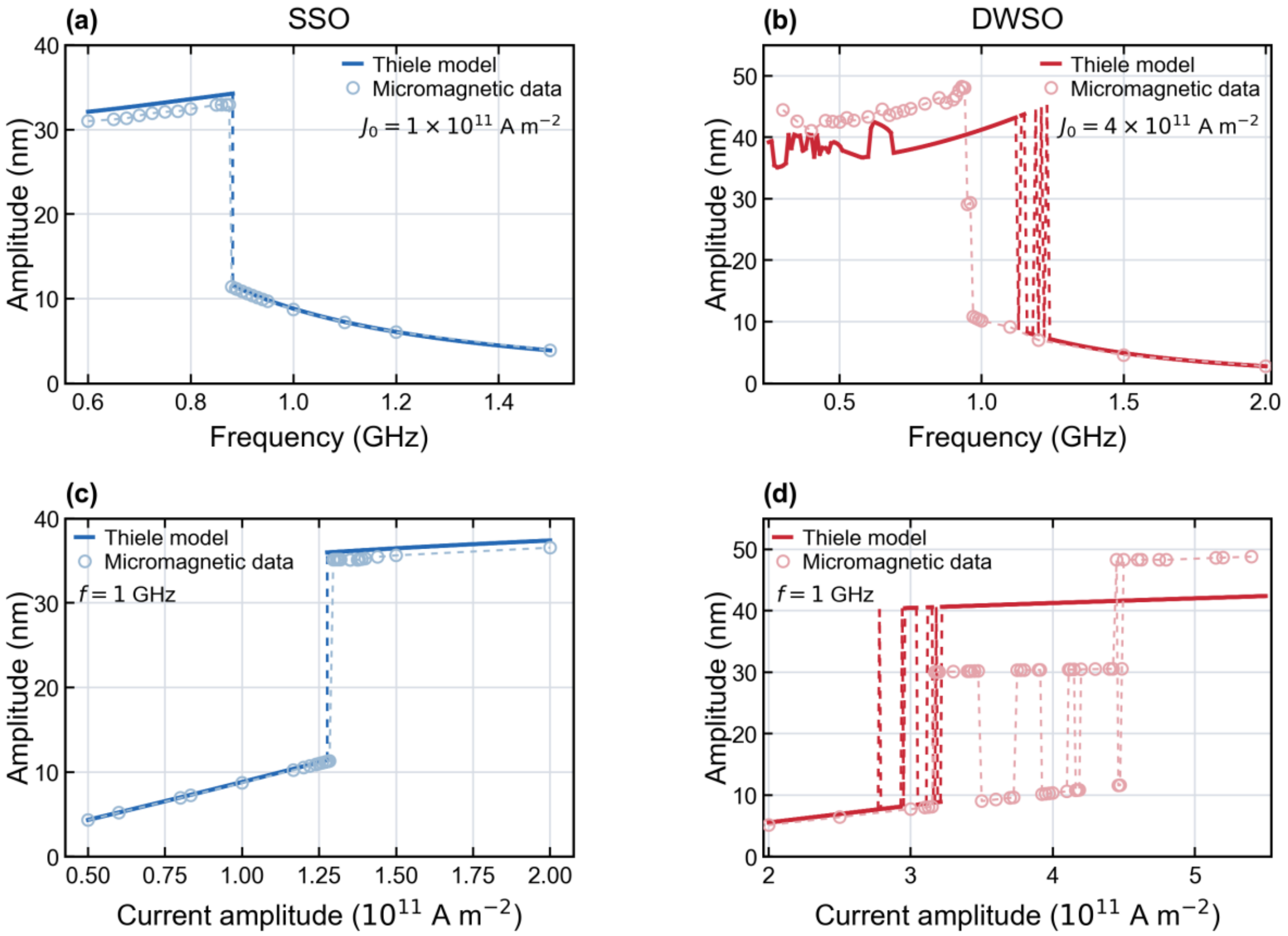

**Fig. 2** Current-controlled oscillation amplitudes from the reduced Thiele model and micromagnetic simulations at 0 K. The left and right columns show the SSO and DWSO, respectively. (a, b) Frequency scans at $j_0 = 1.0 \times 10^{11}$ and $4.0 \times 10^{11}$ A $\text{m}^{-2}$. (c, d) Current-amplitude scans at $f = 1$ GHz. Solid curves show Thiele-model amplitudes; pale open circles show micromagnetic amplitudes

Figure 2 compares the oscillation branches obtained from the reduced Thiele model and micromagnetic simulations. Both approaches resolve small-amplitude oscillation (SAO) and large-amplitude oscillation (LAO) in the SSO, with close agreement in excursion size and the drive conditions at which the selected response changes.

In Fig. 2(a), the model changes from $A = 34.25$ to 11.57 nm between 0.88176 and 0.88182 GHz, compared with the micromagnetic drop from approximately 33 to 11 nm between 0.875 and 0.880 GHz. In Fig. 2(c), its current-induced jump occurs between 1.27651 and $1.27660 \times 10^{11}$ A $m^{-2}$, close to the micromagnetic interval 1.284–1.296 $\times 10^{11}$ A $m^{-2}$. This agreement supports nonlinear boundary confinement as a leading ingredient of the SSO branch selection and is consistent with the limit-cycle-bifurcation picture established previously [31].

For the DWSO, both approaches also permit large and small excursions, including repeated changes between them, but the agreement is limited to this overall response pattern: the large-amplitude values and switching conditions differ substantially. Micromagnetic frequency scan drops from approximately 48 nm at 0.94 GHz to 29 nm at 0.95 GHz and 11 nm at 0.97 GHz, whereas the Thiele model alternates between large and small responses mainly over 1.13–1.24 GHz [Fig. 2(b)]. The current scan likewise differs in its switching sequence and large-amplitude values [Fig. 2(d)]. Additionally, none of the 527 independently initialized DWSO model conditions produces the approximately 30 nm intermediate-amplitude branch resolved by micromagnetic results. The discrepancies point to an important role for coupling between wall translation and internal deformation, such as curvature, twist and flexural motion [33–35], which the single-coordinate Thiele model omits. Representative trajectories are compared in Online Resource 1, Fig. S1.

The reduced DWSO model supports coexisting stable SAO and LAO responses within the switching regions in Figs. 2(b) and 2(d). When the drive frequency or current amplitude is varied stepwise, using the final state at each step as the initial state for the next, each response follows its corresponding amplitude branch and retraces that branch when the sweep direction is reversed (Online Resource 1, Sect. S1.4 and Fig. S2). These tests demonstrate coexisting stable periodic responses and preparation-dependent branch selection, consistent with a bifurcation picture. In comparison, the micromagnetic DWSO exhibits an additional intermediate branch. Continuous current scans at $f = 1$ GHz retain three distinct oscillatory responses at the common tested current amplitudes (4.4625, 4.4750, and 4.4875) $\times 10^{11}$ A $m^{-2}$ (Online Resource 1, Fig. S3). At $j_0 = 4.4750 \times 10^{11}$ A $m^{-2}$, their amplitudes are approximately 11.60, 30.53, and 48.28 nm, depending on current history; the intermediate response repeats over three drive periods. These trajectories provide evidence for micromagnetic tristability over the recorded windows and reveal an intermediate response not reproduced by the independently initialized Thiele scans.

At lower frequencies, however, the large-amplitude DWSO response can become irregular. Its amplitude exhibits pronounced nonmonotonic variations with frequency in both the reduced Thiele model and micromagnetic simulations (Fig. 2(b)), whereas the SSO branch varies smoothly (Fig. 2(a)). To examine the temporal regularity underlying this contrast, we analyze the reduced-model trajectories at every sampled drive frequency using 50 recorded cycles after 1000 warm-up cycles. All 103 SSO frequencies from 0.60 to 1.50 GHz exhibit drive-periodic motion. The 176 DWSO frequencies from 0.25 to 2.00 GHz instead comprise 147 single-period responses, 19 responses with periods of 2–8 drive cycles, and 10 records without resolved recurrence at lags of 1–12 drive cycles (Online Resource 1, Fig. S4). In the sampled DWSO grid, single-period motion occupies 0.27–0.31, 0.51–0.60 and 0.69–2.00 GHz; the lower-frequency gaps contain interspersed multicycle and unresolved responses, and 0.61–0.68 GHz supports a three-period response. These finite-record tests distinguish periodic structure from unresolved irregularity but do not establish chaos at every unresolved point. At 0.25 GHz, the bounded nonperiodic Poincaré set and positive largest response Lyapunov exponent, approximately $+0.0651$ $ns^{-1}$, independently support chaos in the prescribed DWSO model; the largest SSO response Lyapunov exponent at the same frequency is approximately $-0.7523$ $ns^{-1}$ (Online Resource 1, Fig. S5). At 0.6 GHz, the largest DWSO response Lyapunov exponent is approximately $-0.2354$ $ns^{-1}$ and its section is a single point (Online Resource 1, Fig. S6), consistent with the regular window identified by the frequency scan.

Micromagnetic DWSO trajectories likewise exhibit cycle-dependent waveform modulation at selected operating conditions, including the low-frequency example in Online Resource 1, Fig. S1(l). Reduced repeatability is nevertheless unfavorable for the waveform-conversion task considered below: among large-amplitude micromagnetic DWSO states, stronger cycle-to-cycle irregularity is associated with larger sine-to-square conversion error (Online Resource 1, Sect. S2 and Fig. S7).

Branch selection is consequential for reservoir computing because it changes the region of state space explored by the soliton, the strength and duration of its interaction with the confining boundaries, and the waveform distortion retained in the sampled magnetic state. Figure 2 therefore supplies the dynamical basis for the frequency-dependent nonlinearity and memory measurements considered next.

## 2.2 Drive frequency redistributes nonlinear and memory resources

The branch selection established in Figure 2 raises a computationally consequential question: does the electrical drive merely rescale the orbit, or does it redistribute the resources available to the reservoir? Figure 3 addresses this question for the same SSO and DWSO devices by combining the frequency-dependent oscillation amplitude with three complementary measures of nonlinearity, linear fading memory and nonlinear parity memory based on micromagnetic results.

For the SSO, all three nonlinearity measures resolve the amplitude-branch transition (Fig. 3(a)). The coherent Fourier metric $\mathrm{NL_F}$ quantifies the phase-locked power in harmonics $n = 2$–$20$ relative to the coherent AC power in $n = 1$–$20$ [36]. The other two regression constructions follow the spatial-analysis framework of Love et al. [17] and its PRC*py* implementation [37]: PRC*py*-compatible NL is one minus the equal-channel mean linearity obtained by reconstructing each $m_x$ channel from a finite input history, whereas variance-weighted NL gives dynamically active channels greater weight (Online Resource 1, Sect. S3.1). When the frequency increases from 0.875 to 0.880 GHz, the amplitude collapses from 33 to 11 nm. Across the same step, $\mathrm{NL_F}$ falls from 0.89 to 0.42, PRC*py*-compatible NL from 0.72 to 0.34 and variance-weighted NL from 0.89 to 0.43. At 1.5 GHz, the amplitude is only 4 nm; $\mathrm{NL_F}$ and variance-weighted NL have decreased to 0.07 and 0.09, respectively, although the equal-channel PRC*py* value remains 0.26. Thus, the three estimators agree on the branch-induced reduction in nonlinear response, while their absolute values retain the expected dependence on channel weighting and on the definition of the linearly explainable response.

The intermediate DWSO branch produces a more informative separation between the estimators (Fig. 3(b)). From 0.94 to 0.95 GHz, the amplitude decreases from 48 to 29 nm and $\mathrm{NL_F}$ decreases from 0.64 to 0.31, as indicated by the lower black circle. In contrast, PRC*py*-compatible NL increases from 0.76 to 0.89 and variance-weighted NL from 0.76 to 0.91, as indicated by the upper black circle. At 0.94 GHz, only 31.0% of the dynamic $m_x$ power is cycle-incoherent (Eq. (S6) in Online Resource 1); this fraction rises sharply to 83.7% at 0.95 GHz and remains similarly high at 83.4% at 0.96 GHz. The regression-based measures include this linearly unexplained multicycle component, whereas $\mathrm{NL_F}$ is evaluated from the ten-cycle phase mean and emphasizes drive-locked harmonic distortion. Once the DWSO enters the SAO branch at 0.97 GHz, the three estimates converge to 0.25, 0.24 and 0.27. Their separation in the intermediate branch therefore diagnoses a mixture of phase-locked distortion and cycle-incoherent or model-unexplained response.

Additional 0 K simulations at 5, 10, 20, 30, 50 and 70 GHz, omitted from Figs. 3(a) and 3(b) to preserve the resolution of the low-frequency transitions, confirm that the phase-coherent nonlinear contribution remains small in the high-frequency, small-excursion regime. For the SSO, $\mathrm{NL_F}$ is at most $3.29 \times 10^{-3}$ across these six frequencies. For the DWSO, it is 0.048 at 5 GHz and no greater than $1.12 \times 10^{-3}$ from 10 to 70 GHz.

Figures 3(c) and 3(d) provide the mechanical context for this redistribution through the trajectory-conditioned center acceleration under free release; its reconstruction is detailed in Online Resource 1, Sect. S1.1. For the SSO, this acceleration remains close to zero over small and intermediate displacements but rises steeply beyond approximately 20 nm (Fig. 3(c)). This behavior is consistent with the non-Hookean soliton–boundary repulsion identified in our earlier SSO study [31].

The DWSO landscape is more structured. Its projected acceleration reaches $-1.2 \times 10^{12}$ $\mathrm{m\ s^{-2}}$ near 14 nm, changes sign at approximately 26 nm and then rises to $6.8 \times 10^{12}$ $\mathrm{m\ s^{-2}}$ at 50 nm (Fig. 3(d)). The strongly increasing high-displacement part again indicates nonlinear boundary confinement. However, the negative segment and sign change are inconsistent with the positive-stiffness single-well approximation used here and may reflect contributions from wall deformation and other internal degrees of freedom to the center response.

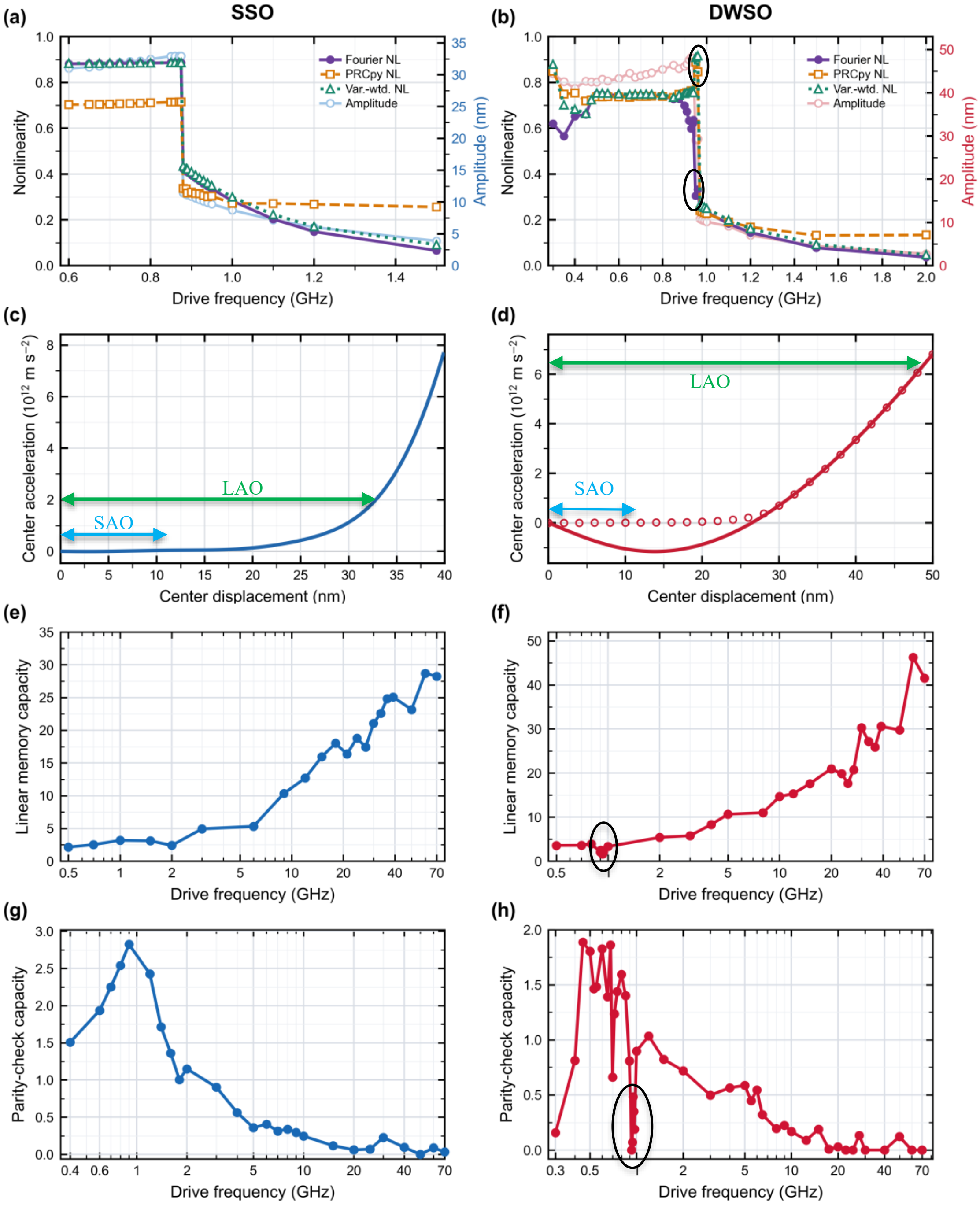

**Fig. 3** Drive-frequency redistribution of nonlinear and memory resources in the SSO and DWSO at 0 K. Left: SSO; right: DWSO. (a, b) Three complementary nonlinearity (NL) estimators (left ordinate)—phase-coherent Fourier NL, PRC*py*-compatible equal-channel NL and variance-weighted NL—and center-excursion amplitude $A$ (pale curve, right ordinate). (c, d) Center acceleration reconstructed by Fourier fitting of independent 0 K free releases, plotted against the excursion magnitude. Red open circles in (d) show the prescribed restoring law of the auxiliary model in Eq. (3). (e, f) Linear memory capacities (LMC) evaluated with a delay cutoff $K = 60$. (g, h) Parity-check capacity (PCC). For NL, LMC and PCC, $j_0 = 1.0 \times 10^{11}$ A $m^{-2}$ for the SSO and $4.0 \times 10^{11}$ A $m^{-2}$ for the DWSO

For the SSO, the SAO excursion remains within the weak-restoring-acceleration central region, whereas the LAO excursion extends into the strongly nonlinear boundary region, as indicated by the arrows in Fig. 3(c). The DWSO LAO also samples the steep outer branch, while the SAO stays in the weak region. These comparisons provide a plausible mechanical link between excursion size and nonlinear response without identifying boundary confinement as the sole source of the measured NL.

Besides nonlinearity, fading memory is another essential reservoir resource. Linear memory capacity (LMC) is quantified by training a separate linear readout to reconstruct the input at each symbol delay $k$ and summing the held-out squared Pearson correlations up to a cutoff $K$ (Online Resource 1, Sect. S3.2). Figures 3(e) and 3(f) show $\mathrm{LMC}_{1:60}$, where the SSO and DWSO capacities generally increase with drive frequency and reach sampled maxima of 28.7 and 46.3, respectively, at 60 GHz, and remain at 28.2 and 41.5 at 70 GHz. The DWSO nevertheless exhibits a pronounced local reduction in LMC near the branch-transition region, as indicated by the black circle in Fig. 3(f). Thus, higher-frequency driving supports substantially more delayed linear reconstruction within the tested 60-symbol window. These capacities are measured in symbol delays. Because one symbol occupies one carrier period, increasing frequency shortens the physical symbol duration, so the capacity increase alone does not establish a longer memory time in physical units.

Nonlinear memory is quantified by the parity-check capacity (PCC), which sums the positive held-out $R^2$ scores of separate linear readouts trained to reconstruct the parity of the most recent $k$ binary inputs for $k = 2–20$ (Online Resource 1, Sect. S3.3). This nonlinear memory concentrates at low frequency (Figs. 3(g) and 3(h)). The SSO reaches PCC = 2.83 at 0.9 GHz and decreases to 0.246 at 10 GHz, and decreases further at higher frequencies. The DWSO reaches PCC = 1.89 at 0.45 GHz and remains below 0.19 at and above 10 GHz. Its low-frequency curve exhibits pronounced local fluctuations. Near the intermediate-amplitude branch identified under sinusoidal driving (Fig. 2(b)), PCC falls to $6.07 \times 10^{-4}$ at 0.93 GHz, then rises to 0.071, 0.483 and 0.350 at 0.94, 0.95 and 0.96 GHz, respectively, as indicated by the black circle. This structure suggests sensitivity to the detailed wall response near branch changes.

Figure 3 therefore demonstrates that drive frequency reconfigures a resource vector rather than optimizing one universal property. Low-frequency driving generally provides stronger phase-locked nonlinear transformation and parity memory. High frequency, on the other hand, increases delayed linear reconstruction under the present symbol encoding. We next test whether these electrically selected resource profiles yield distinct operating windows for signal conversion, chaotic-series prediction and NARMA10 processing.

## 2.3 Frequency-selected resource profiles produce task-specific performance windows

Resource metrics become practically relevant only if their electrical reconfiguration produces distinct task-performance windows. Figure 4 compares three benchmarks at 0 K: sine-to-square conversion (Online Resource 1, Sect. S4.1), Mackey–Glass (MG) prediction 10 MG time units ahead (Online Resource 1, Sect. S4.2) and NARMA10 emulation (Online Resource 1, Sect. S4.3). All three tasks use a strictly linear ridge readout; no polynomial feature expansion or nonlinear output layer is introduced.

The waveform-conversion task exhibits the most direct correspondence with the oscillation branches identified in Fig. 2. For the clean SSO with no noise added, test MSE remains below $1.8 \times 10^{-10}$ from 0.60 to 0.875 GHz, but increases from $5.1 \times 10^{-11}$ at 0.875 GHz to $4.5 \times 10^{-4}$ at 0.880 GHz, coincident with the large-to-small-amplitude transition (Fig. 4(a)). The clean DWSO response is more structured (Fig. 4(b)): its MSE reaches $2.3 \times 10^{-13}$ at 0.8 GHz and remains negligible over much of the regular 0.40–0.85 GHz large-amplitude branch, whereas large-amplitude states from 0.90 to 0.94 GHz give MSE values of $2.6 \times 10^{-2}$–1.1 before the error falls to $1.9 \times 10^{-3}$ in the intermediate-amplitude state at 0.95 GHz. Large amplitude is therefore not sufficient to guarantee low conversion error. Within the large-amplitude DWSO subset, the center-trajectory cycle-nonrepeatable variance fraction is strongly rank-associated with conversion error (Spearman $\rho = 0.966$ for the 22 same-run pairs; Online Resource 1, Fig. S7).

The two displayed state-noise controls preserve the branch-dependent frequency structure while separating readout protocols. C→N evaluates a fixed clean-trained readout after zero-mean Gaussian perturbations are added to saved test states; N→N refits the readout on noisy training states and evaluates independently perturbed test states. The curves show the arithmetic mean over 30 repetitions at $\sigma = 10^{-3}$. Their ordering is protocol and frequency dependent, but both support the conclusion that drive-frequency selection changes task-relevant nonlinear transformation.

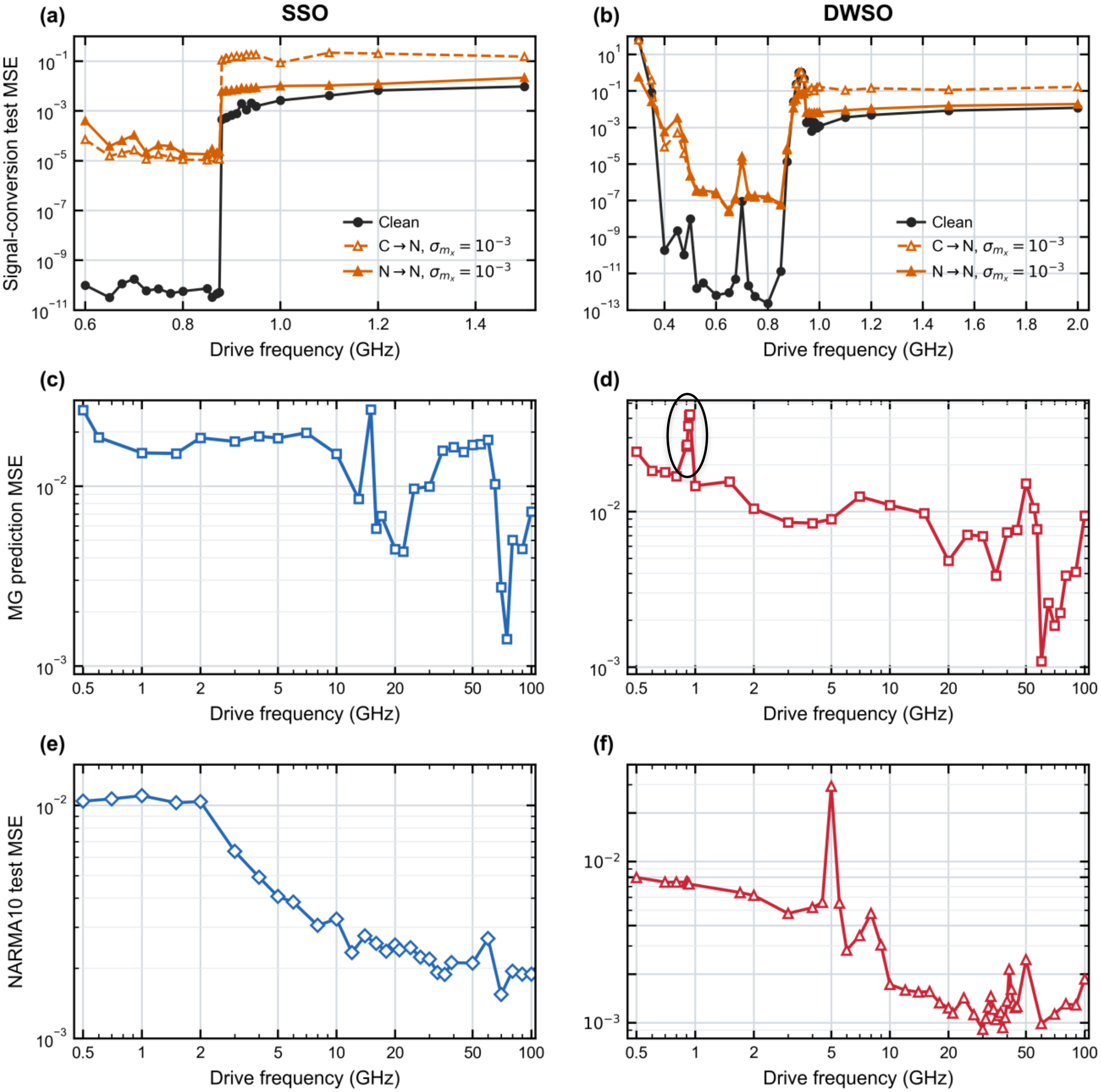

**Fig. 4** Drive-frequency selection produces task-dependent computational performance windows at 0 K. The left and right columns show the SSO and DWSO. (a, b) Sine-to-square conversion. Ten carrier cycles are sampled at 40 phases per cycle; full layer-0 $m_x$ states feed a linear ridge readout using 280 training and 120 held-out test states. Clean denotes clean training and testing with no noise added. C→N evaluates a fixed clean-trained readout after Gaussian test-state perturbation; N→N retrains on noisy states and tests on an independent perturbation. Noisy curves show 30-repetition means. (c, d) Mackey–Glass (MG) prediction 10 MG time units ahead for $N = 4000$. Eight phase-resolved layer-0 $m_z$ snapshots per carrier period are pooled over non-overlapping $8 \times 8$ blocks, yielding 1024 nominal features; linear ridge uses a 50-symbol purge and a 707-symbol sealed test. (e, f) NARMA10 for $N = 4000$ using the same $m_z$, eight-phase and $8 \times 8$-pooled state, training-set standardization and linear ridge. DWSO runs at 0.94, 1.0 and 1.3 GHz ended in wall annihilation and therefore have no task-error point

Consistent with the high-frequency, small-excursion and weakly nonlinear regime identified above, six additional clean-state evaluations at 5, 10, 20, 30, 50 and 70 GHz do not reproduce the near-zero conversion errors of the regular low-frequency states. The sealed-test MSE ranges from 0.036 to 0.048 for the SSO and from 0.026 to 0.055 for the DWSO. Although all values remain below the constant-mean baseline of 0.25, the high-frequency states are less effective for signal conversion than the optimal low-frequency branches.

Figures 4(c) and 4(d) show MG prediction 10 MG time units ahead, corresponding to a 50-sample shift of the sequence stored at $\Delta t = 0.2$ ($\beta = 0.2$, $\gamma = 0.1$, $n = 10$ and $\tau = 21$, Online Resource 1, Sect. S4.2). Both devices use layer-0 $m_z$ sampled at eight phases per carrier period and pooled over non-overlapping $8 \times 8$ blocks, yielding 1024 nominal features. The updated scans contain 30 SSO and 34 DWSO frequency points. The SSO sealed-test MSE decreases from $2.65 \times 10^{-2}$ at 0.5 GHz to its sampled minimum of $1.41 \times 10^{-3}$ at 75 GHz, while the DWSO decreases from $2.43 \times 10^{-2}$ at 0.5 GHz to $1.09 \times 10^{-3}$ at 60 GHz. Local increases near 15 GHz for the SSO and 50 GHz for the DWSO show nonmonotonic frequency dependence. The DWSO also exhibits a pronounced increase in MG prediction error near the branch-transition region around 0.9–0.94 GHz, highlighted by the black circle in Fig. 4(d). This deterioration is consistent with the reductions in LMC and PCC over the same frequency interval in Figs. 3(f) and 3(h).

NARMA10 is evaluated for $N = 4000$ with the same layer-0 $m_z$, eight-phase and non-overlapping $8 \times 8$-pooled state definition, training-set standardization and linear ridge regression (Figs. 4(e) and 4(f), Online Resource 1, Sect. S4.3). For SSO, the MSE decreases from $1.04 \times 10^{-2}$ at 0.5 GHz to a sampled minimum of $1.54 \times 10^{-3}$ at 70 GHz. For DWSO, the corresponding values are $7.97 \times 10^{-3}$ at 0.5 GHz and $9.09 \times 10^{-4}$ at 30 GHz. Both displayed curves favor higher frequencies overall, with local reversals. A constant predictor fixed to the training-target mean gives MSEs of 0.0151 and 0.0101 for these SSO and DWSO sequences, respectively. The DWSO also exhibits a local increase to MSE = 0.0293 at 5 GHz, exceeding its constant-output baseline.

Taken together, Fig. 4 establishes task-dependent operating windows using the same linear readout family throughout. Low-frequency, regular large-amplitude motion supports accurate nonlinear waveform conversion, whereas MG and NARMA10 favor substantially higher frequencies. Drive frequency therefore serves as an electrical operating-point selector without changing device geometry or adding a nonlinear readout. We next examine whether this resource landscape survives at 300 K.

## 3 Resource reconfiguration under thermal fluctuations at 300 K

### 3.1 Frequency-programmable resource profiles persist at 300 K

Finite-temperature operation tests whether electrically selected resource profiles remain distinguishable in the presence of stochastic magnetization fluctuations. Figure 5 characterizes the two devices at 300 K using Gilbert damping $\alpha = 0.02$ and $6 \times 6 \times 2$ $nm^3$ cells (parameter set II); the full parameter sets and protocols are specified in the Methods and Online Resource 1, Sect. S5.1 and Fig. S8.

For the SSO at $j_0 = 1.0 \times 10^{12}$ A $m^{-2}$, the robust center amplitude decreases from 41.7 nm at 0.5 GHz to 12.2 nm at 2.0 GHz, with the SSO amplitude band describing variation across ten recorded cycles [Fig. 5(a)]. Coherent-Fourier NL also decreases overall, from 0.730 to 0.368, while PRCpy-compatible NL remains between 0.902 and 0.953. The amplitude therefore tracks the coherent harmonic contribution more closely than the equal-channel regression estimate: their frequency-indexed Pearson correlations are 0.940 and 0.676, respectively, with 0.709 for variance-weighted NL.

The DWSO retains large PRCpy-compatible and variance-weighted NL, whereas coherent-Fourier NL varies nonmonotonically [Fig. 5(b)]. Its center motion is unstable from cycle to cycle and exhibits drift (Online Resource 1, Fig. S9), preventing reliable extraction of a representative oscillation amplitude. The full-field NL diagnostics therefore cannot be interpreted from center oscillations alone. Whether the measured NL provides a useful nonlinear transformation must instead be assessed through task performance.

The memory measurements are demonstrated in Figs. 5(c)–5(f). For the SSO, both paired input/thermal-seed realizations maximize LMC at 4 GHz (0.48 and 0.51) and fall below 0.1 from 20 GHz onward. The DWSO instead reaches 4.56 at 9.5 GHz and 4.50 at 11.5 GHz for the two seed pairs, respectively, before decreasing to 0.04 and 0.03 at 70 GHz. Both DWSO curves locate the same intermediate-frequency window, although their peak positions and magnitudes depend on the seed pair (Online Resource 1, Sect. S5.3).

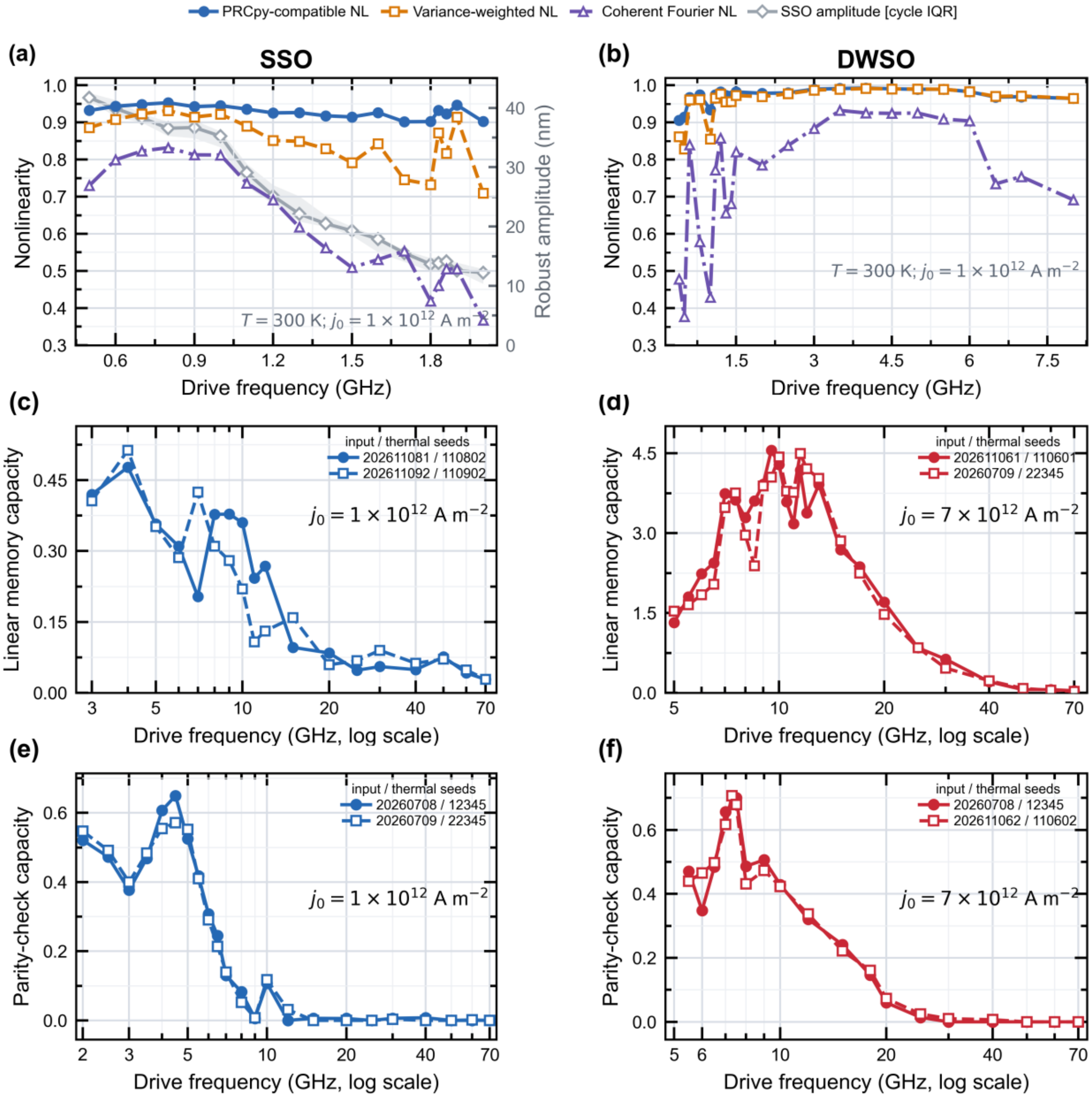

**Fig. 5** Frequency-dependent nonlinear and memory resources at 300 K. The left and right columns show the SSO and DWSO, respectively. (a, b) PRCpy-compatible, variance-weighted and phase-aligned coherent-Fourier nonlinearity (NL), computed from the complete layer-0 $m_x$ state. In (a) only, the right axis shows the median of ten cycle-wise Huber fundamental center amplitudes, with the grey band denoting the cycle interquartile range. No DWSO amplitude is reported because its unstable, drifting center motion prevents reliable amplitude extraction. (c, d) Linear memory capacity (LMC) for two paired input/thermal seeds. (e, f) Parity-check capacity (PCC). LMC and PCC use $N = 4000$, one carrier period per symbol and eight phase-resolved full-resolution $m_z$ states. Panels (a, b) use $j_0 = 1.0 \times 10^{12}$ A $m^{-2}$ for both devices. LMC and PCC use $j_0 = 1.0 \times 10^{12}$ A $m^{-2}$ for the SSO and $7.0 \times 10^{12}$ A $m^{-2}$ for the DWSO, with relative input modulation $\varepsilon = 0.7$. Panels (a,b) use uniform anisotropy, whereas the memory protocols retain the fixed confinement profiles specified in Methods

Nonlinear parity memory is likewise localized at intermediate frequency. Across the two paired input/thermal-seed realizations, the SSO PCC peaks at 4.5 GHz with values of 0.65 and 0.57, whereas the DWSO peaks at 7.5 and 7.3 GHz with values of 0.70 and 0.71, respectively; from 40 to 70 GHz, all four curves are at or below 0.008. Figure 5 therefore shows that frequency selection survives at 300 K while adding the practical requirements of stochastic reproducibility.

As a complementary parameter-set check, parameter set II was characterized at 0 K (Online Resource 1, Sect. S6 and Fig. S10). Its NL follows the frequency-dependent amplitude, higher frequencies favor greater LMC over the sampled range, and its PCC exhibits an intermediate-frequency maximum, all qualitatively consistent with Fig. 3.

## 3.2 Frequency-selected task performance and repeated-acquisition denoising at 300 K

Having established that drive frequency redistributes resources at 300 K, Figure 6 tests whether the selectivity persists in computation. All panels use strictly linear ridge readouts. The protocols are task specific: conversion averages 32 thermal magnetization trajectories before state construction, whereas the MG and NARMA10 frequency sweeps use one thermal realization per frequency. See Online Resource 1, Sects. S7.1 – S7.3 for details.

For sine-to-square conversion at $j_0 = 1.0 \times 10^{12}$ A $m^{-2}$, the 32-realization state average retains a pronounced frequency dependence (Figs. 6(a) and 6(b)). The SSO test MSE increases from 0.096 at 0.5 GHz to 0.22 at 1.1 GHz and then decreases to 0.17 at 2.0 GHz. The DWSO response is more strongly non-monotonic: its MSE rises from 0.05 at 0.4 GHz to 0.30 at 1.5 GHz, but a second low-error window develops at higher frequency, reaching 0.05 at 6.5 GHz and remaining 0.07 at 8 GHz. The corresponding single-realization controls show the same broad frequency dependence (Online Resource 1, Figs. S11(a) and S11(b)); notably, the DWSO MSE remains comparatively low above 6.5 GHz, confirming that the high-frequency low-error window is not created solely by thermal-state averaging.

Conversion MSE is a task-level proxy for usable nonlinear transformation, not a direct estimator of NL. The held-out binary target has an independently verified constant-output baseline MSE of 0.25. In the extended-frequency control, the SSO remains close to this baseline over much of 3 – 9 GHz: its best 32-seed state-average MSE is 0.20 at 4 GHz, while several single-seed points exceed 0.25 (Online Resource 1, Fig. S11(c)). The DWSO control at a current-density amplitude of $7.0 \times 10^{12}$ A $m^{-2}$ shows the opposite frequency selection: single-seed MSE is above the baseline at 3 and 4 GHz, falls below it from 5 GHz, and the 32-seed state average reaches 0.029 at 7 GHz over its measured 6-9 GHz range (Online Resource 1, Fig. S11(d)). For single thermal seed 12345, the DWSO minimum is 0.054 at 7.3 GHz, preserving the low-error window near 7 GHz seen after 32-realization state averaging.

For MG prediction 10 MG time units ahead ($\beta = 0.2$, $\gamma = 0.1$, $n = 10$ and $\tau = 17$, Online Resource 1, Sect. S7.2), the lowest sealed-test MSE is 0.063 at 2 GHz for the SSO and 0.014 at 7.3 GHz for the DWSO (Figs. 6(c) and 6(d)). The SSO curve remains close to the constant-mean baseline (0.067) over most of the sampled range, whereas the DWSO retains a distinct low-error window around 7 GHz.

A related frequency window appears for NARMA10 (Figs. 6(e) and 6(f)). The lowest test MSE is 0.014 at 3 GHz for the SSO and 0.008 at 7.3 GHz for the DWSO, in comparison to the training-mean constant baseline MSE of 0.016. In signal-conversion controls, the SSO at $j_0 = 1.0 \times 10^{12}$ A $m^{-2}$ remains broadly near the constant-mean MSE baseline of 0.25 from 3 to 9 GHz (Online Resource 1, Fig. S11(c)), whereas the 32-seed DWSO state average at $j_0 = 7.0 \times 10^{12}$ A $m^{-2}$ lies below this baseline from 6 to 9 GHz and reaches 0.029 at 7 GHz (Online Resource 1, Fig. S11(d)). This common DWSO window near 7 GHz coincides qualitatively with the intermediate-frequency linear memory and nonlinear parity-memory resources in Figs. 5(d) and 5(f) and with the independent conversion control, suggesting a useful overlap of nonlinear transformation and memory. By contrast, the SSO retains appreciable memory over approximately 3 – 10 GHz (Figs. 5(c) and 5(e)) but offers weaker task-usable nonlinear transformation, consistent with its higher MG and NARMA10 errors.

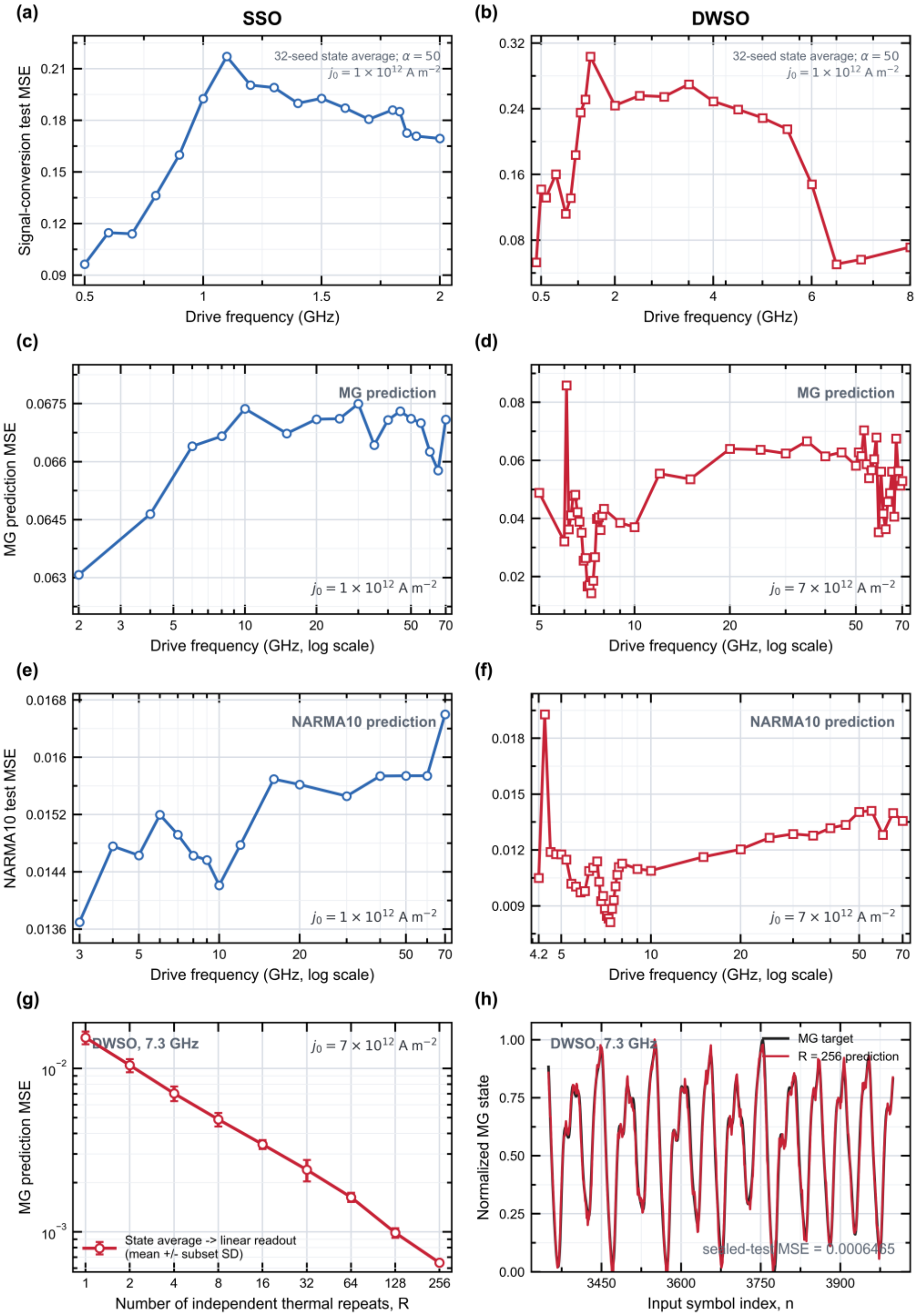

**Fig. 6** Frequency-selective computation and repeated-acquisition denoising at 300 K. The left and right columns show the SSO and DWSO, respectively, in panels (a)–(f). (a, b) Sine-to-square conversion for 32-thermal-seed state averages with a fixed strictly linear ridge readout. (c, d) MG prediction MSE for a horizon of 10 MG time units. (e, f) NARMA10 processing MSE. (g) DWSO MG prediction MSE at 7.3 GHz versus the number of independently acquired thermal realizations averaged in physical-state space before readout. (h) Complete 650-point sealed-test MG target and the $R = 256$ state-average prediction for the same prediction horizon

Repeated acquisition provides a complementary route to suppressing thermal noise (Online Resource 1, Sect. S7.4). At 7.3 GHz, averaging aligned layer-0 DWSO states before readout reduces the mean sealed-test MG MSE from $1.5 \times 10^{-2}$ at $R = 1$ to $6.5 \times 10^{-4}$ at $R = 256$, an approximately 24-fold reduction (Figs. 6(g) and 6(h)). As a separate experimental reference point, an iono–magnonic spin-wave reservoir reported an MSE of $1.08 \times 10^{-3}$ for ten-step-ahead MG prediction using a 5000-step sequence and 500-fold waveform averaging to improve the measurement signal-to-noise ratio [38]. Repeated acquisition also improves DWSO NARMA10 emulation: the displayed single-acquisition mean is $7.9 \times 10^{-3}$, the two disjoint $R = 256$ groups give $(3.726 \pm 0.044) \times 10^{-3}$ (mean ± sample s.d.), and averaging all 512 realizations gives $3.466 \times 10^{-3}$ (Online Resource 1, Fig. S12(b)). Using the variance-normalized error metric commonly reported for NARMA10, the $R = 512$ DWSO result corresponds to a test NMSE of 0.221, whereas an experimental interconnected magnetic-nanoring reservoir using a 50-node rotating-neuron architecture reported 0.359 [20]. Because the protocols and computational resources differ, these values provide a scale reference rather than a protocol-matched performance ranking. By contrast, repeated acquisition produces only a modest reduction in the SSO NARMA10 error (Online Resource 1, Fig. S12(a)).

Together, Figs. 5 and 6 show that finite temperature does not erase drive-selected task regimes with strictly linear readouts throughout. Repeated physical-state acquisition suppresses realization-specific fluctuations at an explicit latency and energy cost, while the eight-phase, $8 \times 8$-pooled MG and NARMA10 states show that this selectivity survives substantial spatial compression. For the single thermal realization, the 7.3-GHz DWSO MG MSE increases only moderately, from 0.014 with $8 \times 8$ pooling to 0.017 with $16 \times 16$ pooling, but reaches 0.025 with $32 \times 32$ pooling. Thus, $16 \times 16$ pooling reduces the eight-phase feature count from 1024 to 256 with a 21% MSE penalty. It also leaves only an $8 \times 4$ array of 32 spatial sensing regions per phase, which could substantially simplify an experimental readout layout. The extensive experimental foundation for current-driven domain-wall [39–42] and skyrmion motion [43–46] further provides a favorable basis for implementing TMSSO-based physical reservoirs.

# 4 Discussion and conclusions

Micromagnetic simulations identify current-controlled computational operating windows in skyrmion and domain-wall spring oscillators. The reduced Thiele model helps interpret the oscillation branches selected by current amplitude and frequency, while frequency-dependent measurements connect the magnetic response to NL, LMC, PCC and task performance through strictly linear readouts. At 0 K, regular low-frequency motion supports accurate sine-to-square conversion, whereas higher frequencies improve delayed linear reconstruction and favor MG prediction and NARMA10 emulation under the present symbol encoding. Large-amplitude wall motion can nevertheless give poor conversion, and the intermediate branch combines increased regression-based NL with reduced phase-coherent distortion. Complementary resource diagnostics and trajectory regularity therefore resolve response components whose computational value must be assessed against the task.

The 300 K configurations retain frequency-dependent resource and task-performance profiles, with a useful domain-wall window near 7 GHz. At 7.3 GHz, averaging 256 independent thermal state realizations gives a Mackey–Glass MSE of $6.5 \times 10^{-4}$; averaging 512 gives a NARMA10 MSE of $3.47 \times 10^{-3}$. Repeated acquisition improves accuracy but requires additional acquisition time and energy, which remain to be quantified experimentally. Because one carrier period represents one input symbol, changing frequency also changes physical symbol duration, so the present encoding does not isolate branch selection from time-scale matching. Experimental implementation will require integrated current delivery, electrical state sensing and monitoring of soliton retention. The results provide operating windows and acquisition requirements for testing TMSSO-based task adaptation.

# 5 Methods

## 5.1 Micromagnetic simulations

Micromagnetic simulations were carried out using MuMax3 (version 3.12) [47]. The skyrmion spring oscillator (SSO) comprises a synthetic-antiferromagnetic bilayer hosting a compensated pair of Néel skyrmions, whereas the domain-wall spring oscillator (DWSO) comprises a single ferromagnetic strip hosting a Néel domain wall. The effective field includes exchange, magnetostatic, perpendicular anisotropy and interfacial Dzyaloshinskii–Moriya contributions. Antiferromagnetic interlayer RKKY coupling is additionally included in the SSO. Open boundary conditions are used in all directions. Current-induced dynamics are modeled through adiabatic and non-adiabatic spin-transfer torques, with spin polarization $P = 0.6$ and non-adiabaticity $\xi = 0.2$.

**Table 1** Micromagnetic parameter sets used for the 0 K and 300 K simulations

| Parameter | 0 K SSO | 0 K DWSO | 300 K SSO | 300 K DWSO |
| --- | --- | --- | --- | --- |
| Temperature, $T$ (K) | 0 | 0 | 300 | 300 |
| Cell size ($nm^3$) | $1 \times 1 \times 1$ | $1 \times 1 \times 1$ | $6 \times 6 \times 2$ | $6 \times 6 \times 2$ |
| Mesh, $N_x \times N_y \times N_z$ | $128 \times 64 \times 2$ | $128 \times 64 \times 1$ | $64 \times 32 \times 2$ | $128 \times 64 \times 1$ |
| Physical size ($nm^3$) | $128 \times 64 \times 2$ | $128 \times 64 \times 1$ | $384 \times 192 \times 4$ | $768 \times 384 \times 2$ |
| Saturation magnetization, $M_s$ ($A\ m^{-1}$) | $5.8 \times 10^5$ | $5.8 \times 10^5$ | $4.0 \times 10^5$ | $4.0 \times 10^5$ |
| Exchange stiffness, $A_{ex}$ ($J\ m^{-1}$) | $15 \times 10^{-12}$ | $15 \times 10^{-12}$ | $15 \times 10^{-12}$ | $15 \times 10^{-12}$ |
| Gilbert damping, $\alpha$ | 0.005 | 0.005 | 0.02 | 0.02 |
| Perpendicular anisotropy, $K_u$ ($J\ m^{-3}$) | $8.0 \times 10^5$ | $8.0 \times 10^5$ | $2.1 \times 10^5$ | $1.5 \times 10^5$ |
| Interfacial DMI, $D$ ($mJ\ m^{-2}$) | 3.0 | 3.0 | 1.5 | 0.6 |
| Interlayer RKKY, $J_{RKKY}$ ($mJ\ m^{-2}$) | −0.4 | not applicable | −1.0 | not applicable |
| Spin polarization, $P$ | 0.6 | 0.6 | 0.6 | 0.6 |
| Non-adiabaticity, $\xi$ | 0.2 | 0.2 | 0.2 | 0.2 |

Table 1 summarizes parameter set I, used for the 0 K calculations, and parameter set II, used for the 300 K calculations. Parameter set I employs 1-nm cubic cells, whereas parameter set II employs $6 \times 6 \times 2$ nm cells together with enlarged lateral dimensions, lower saturation magnetization and higher Gilbert damping. Within each parameter set, the SSO and DWSO retain their device-specific layer number, anisotropy, DMI and lateral dimensions.

The 300 K amplitude, nonlinearity and sine-to-square conversion calculations use the spatially uniform $K_u$ values listed in Table 1. The 300 K LMC, PCC, Mackey–Glass and NARMA10 simulations additionally include the confinement modulation used in their source models: a $36 \times 36\ nm^2$ central square with $K_u = 2.3 \times 10^5\ J\ m^{-3}$ in both SSO layers, against a bulk value of $2.1 \times 10^5\ J\ m^{-3}$, and a 24-nm-wide central well with $K_u = 1.35 \times 10^5\ J\ m^{-3}$ in the DWSO, against a bulk value of $1.5 \times 10^5\ J\ m^{-3}$. The localized modulation is represented by prescribed spatial $K_u$ profiles, corresponding to a proposed implementation by voltage-controlled magnetic anisotropy (VCMA). No gate dynamics or voltage-to-anisotropy conversion is simulated. The VCMA-defined profiles are held fixed during the drive-current sweeps.

Detailed protocols for stochastic dynamics, soliton-center extraction, nonlinearity, linear memory capacity, parity-check capacity, sine-to-square conversion, Mackey–Glass prediction, NARMA10 processing and repeated-acquisition averaging are provided in Online Resource 1. We used Matplotlib to plot the numerical results in Figs. 2–6 and to prepare the graphical abstract from the data in Figs. 4(a) and 4(c).

## 5.2 Use of AI-assisted tools

ChatGPT 5.6 was used to assist with the execution of MuMax3 simulations, data analysis, figure preparation and linguistic editing of the manuscript. It was not used to fabricate, synthesize or independently generate any research data; all reported data were produced by the specified MuMax3 simulations, reduced-model numerical integrations and author-verified analysis workflows. ChatGPT 5.6 and Claude Fable 5 were additionally used to audit the data and computational procedures. All AI-assisted outputs were critically reviewed and verified by the authors, who take full responsibility for the accuracy and integrity of the work.

# Supplementary information

**Online Resource 1** Sections S1–S7 and Figs. S1–S12 describe the reduced model, periodicity and stability tests, micromagnetic trajectories, computational metrics, benchmark protocols and thermal averaging.

# References

1. Maass, W., Natschläger, T., Markram, H.: Real-Time Computing Without Stable States: A New Framework for Neural Computation Based on Perturbations. Neural Comput. 14, 2531–2560 (2002). https://doi.org/10.1162/089976602760407955
2. Liang, X., Tang, J., Zhong, Y., Gao, B., Qian, H., Wu, H.: Physical reservoir computing with emerging electronics. Nat. Electron. 7, 193–206 (2024). https://doi.org/10.1038/s41928-024-01133-z
3. Yan, M., Huang, C., Bienstman, P., Tino, P., Lin, W., Sun, J.: Emerging opportunities and challenges for the future of reservoir computing. Nat. Commun. 15, 2056 (2024). https://doi.org/10.1038/s41467-024-45187-1

4. Torrejon, J., Riou, M., Araujo, F.A., Tsunegi, S., Khalsa, G., Querlioz, D., Bortolotti, P., Cros, V., Yakushiji, K., Fukushima, A., Kubota, H., Yuasa, S., Stiles, M.D., Grollier, J.: Neuromorphic computing with nanoscale spintronic oscillators. Nature 547, 428–431 (2017). https://doi.org/10.1038/nature23011

5. Gartside, J.C., Stenning, K.D., Vanstone, A., Holder, H.H., Arroo, D.M., Dion, T., Caravelli, F., Kurebayashi, H., Branford, W.R.: Reconfigurable training and reservoir computing in an artificial spin-vortex ice via spin-wave fingerprinting. Nat. Nanotechnol. 17, 460–469 (2022). https://doi.org/10.1038/s41565-022-01091-7

6. Lee, O., Wei, T., Stenning, K.D., Gartside, J.C., Prestwood, D., Seki, S., Aqeel, A., Karube, K., Kanazawa, N., Taguchi, Y., Back, C., Tokura, Y., Branford, W.R., Kurebayashi, H.: Task-adaptive physical reservoir computing. Nat. Mater. 23, 79–87 (2024). https://doi.org/10.1038/s41563-023-01698-8

7. Chen, Z., Li, W., Fan, Z., Dong, S., Chen, Y., Qin, M., Zeng, M., Lu, X., Zhou, G., Gao, X., Liu, J.-M.: All-ferroelectric implementation of reservoir computing. Nat. Commun. 14, 3585 (2023). https://doi.org/10.1038/s41467-023-39371-y

8. Kim, J., Park, E.C., Shin, W., Koo, R.-H., Han, C.-H., Kang, H.Y., Yang, T.G., Goh, Y., Lee, K., Ha, D., Cheema, S.S., Jeong, J.K., Kwon, D.: Analog reservoir computing via ferroelectric mixed phase boundary transistors. Nat. Commun. 15, 9147 (2024). https://doi.org/10.1038/s41467-024-53321-2

9. Vandoorne, K., Mechet, P., Van Vaerenbergh, T., Fiers, M., Morthier, G., Verstraeten, D., Schrauwen, B., Dambre, J., Bienstman, P.: Experimental demonstration of reservoir computing on a silicon photonics chip. Nat. Commun. 5, 3541 (2014). https://doi.org/10.1038/ncomms4541

10. Aadhi, A., Di Lauro, L., Fischer, B., Dmitriev, P., Alamgir, I., Mazoukh, C., Perron, N., Viktorov, E.A., Kovalev, A.V., Eshaghi, A., Vakili, S., Chemnitz, M., Roztocki, P., Little, B.E., Chu, S.T., Moss, D.J., Morandotti, R.: Scalable photonic reservoir computing for parallel machine learning tasks. Nat. Commun. 17, 1225 (2026). https://doi.org/10.1038/s41467-025-67983-z

11. Paparelle, I., Henaff, J., García-Beni, J., Gillet, É., Montesinos, D., Giorgi, G.L., Soriano, M.C., Zambrini, R., Parigi, V.: Experimental memory control in continuous-variable optical quantum reservoir computing. Nat. Photonics 20, 413–420 (2026). https://doi.org/10.1038/s41566-026-01880-9

12. Liu, K., Zhang, T., Dang, B., Bao, L., Xu, L., Cheng, C., Yang, Z., Huang, R., Yang, Y.: An optoelectronic synapse based on $\alpha$-$In_2Se_3$ with controllable temporal dynamics for multimode and multiscale reservoir computing. Nat. Electron. 5, 761–773 (2022). https://doi.org/10.1038/s41928-022-00847-2

13. Chen, R., Yang, H., Li, R., Yu, G., Zhang, Y., Dong, J., Han, D., Zhou, Z., Huang, P., Liu, L., Liu, X., Kang, J.: Thin-film transistor for temporal self-adaptive reservoir computing with closed-loop architecture. Sci. Adv. 10, eadl1299 (2024). https://doi.org/10.1126/sciadv.adl1299

14. Guo, X., Yang, W., Xiong, X., Wang, Z., Zou, X.: MEMS reservoir computing system with stiffness modulation for multi-scene data processing at the edge. Microsyst. Nanoeng. 10, 84 (2024). https://doi.org/10.1038/s41378-024-00701-9

15. Fernando, C., Sojakka, S.: Pattern Recognition in a Bucket. In: Banzhaf, W., Ziegler, J., Christaller, T., Dittrich, P., Kim, J.T. (eds.) Advances in Artificial Life. Lecture Notes in Computer Science, vol. 2801, pp. 588–597. Springer, Berlin, Heidelberg (2003). https://doi.org/10.1007/978-3-540-39432-7_63

16. Zohar, J., Pinna, D., van der Laan, G., Hesjedal, T., Safeer, C.K.: Autonomous robotic operation controlled by wave-based neuromorphic hardware. Nat. Commun. 17, 10677 (2026). https://doi.org/10.1038/s41467-026-77661-3

17. Love, J., Msiska, R., Mulkers, J., Bourianoff, G., Leliaert, J., Everschor-Sitte, K.: Spatial analysis of physical reservoir computers. Phys. Rev. Appl. 20, 044057 (2023). https://doi.org/10.1103/PhysRevApplied.20.044057

18. Kurebayashi, H., Finocchio, G., Everschor-Sitte, K., Gartside, J.C., Taniguchi, T., Litvinenko, A., Kumar, A., Åkerman, J., Vasilaki, E., Selçuk, K., Çamsarı, K.Y., Madhavan, A., Fukami, S.: Metrics for spin-based computing. Nat. Rev. Phys. 8, 208–225 (2026). https://doi.org/10.1038/s42254-025-00918-1

19. Stenning, K.D., Gartside, J.C., Manneschi, L., Cheung, C.T.S., Chen, T., Vanstone, A., Love, J., Holder, H., Caravelli, F., Kurebayashi, H., Everschor-Sitte, K., Vasilaki, E., Branford, W.R.: Neuromorphic overparameterisation and few-shot learning in multilayer physical neural networks. Nat. Commun. 15, 7377 (2024). https://doi.org/10.1038/s41467-024-50633-1

20. Vidamour, I.T., Swindells, C., Venkat, G., Manneschi, L., Fry, P.W., Welbourne, A., Rowan-Robinson, R.M., Backes, D., Maccherozzi, F., Dhesi, S.S., Vasilaki, E., Allwood, D.A., Hayward, T.J.: Reconfigurable reservoir computing in a magnetic metamaterial. Commun. Phys. 6, 230 (2023). https://doi.org/10.1038/s42005-023-01352-4

21. Lee, K.H., Park, S., Kang, M., Oh, J., Ahn, W., Lee, H., Yoo, S., Kim, H., Lee, M.K., Choi, S.-Y.: Temporally Reconfigurable Reservoir Computing with Flexible Electrolyte-Gated TFTs for High-Performance Neuromorphic Processing. Adv. Mater. 38, e07979 (2026). https://doi.org/10.1002/adma.202507979

22. Li, Y., Tang, W., Li, Z., Niu, W., Han, S., Miao, X., Yang, R.: Homogeneous Memristors with Tunable Decay Dynamics for Self-Adaptive Reservoir Computing. ACS Nano 19, 28186–28196 (2025). https://doi.org/10.1021/acsnano.5c03500

23. Akashi, N., Yamaguchi, T., Tsunegi, S., Taniguchi, T., Nishida, M., Sakurai, R., Wakao, Y., Nakajima, K.: Input-driven bifurcations and information processing capacity in spintronics reservoirs. Phys. Rev. Res. 2, 043303 (2020). https://doi.org/10.1103/physrevresearch.2.043303

24. Li, J., Huang, A., Zhu, M., Song, G., Yu, G., Qiu, Y., Wang, J., Li, Y., Zhu, H., Zhou, H.: Physical reservoir computing based on spin-torque nano-oscillator and the information processing capacity evaluation. Acta Phys. Sin. 75, 150802 (2026). https://doi.org/10.7498/aps.75.20260144

25. Zheng, T.Y., Yang, W.H., Sun, J., Xiong, X.Y., Li, Z.T., Zou, X.D.: Parameters optimization method for the time-delayed reservoir computing with a nonlinear duffing mechanical oscillator. Sci. Rep. 11, 997 (2021). https://doi.org/10.1038/s41598-020-80339-5

26. Yamaguchi, T., Tsunegi, S., Nakajima, K., Taniguchi, T.: Computational capability for physical reservoir computing using a spin-torque oscillator with two free layers. Phys. Rev. B 107, 054406 (2023). https://doi.org/10.1103/PhysRevB.107.054406

27. Wu, X., Tong, Z., Shao, Q.: Optimizing Reservoir Computing Based on an Alternating Input-Driven Spin-Torque Oscillator. Phys. Rev. Appl. 20, 024069 (2023). https://doi.org/10.1103/PhysRevApplied.20.024069

28. Qiao, S., Zhou, Y., Yan, S., Quan, Z., Yang, W.: A unified framework to explore soliton boundary interaction using topological magnetic soliton spring oscillators. Sci. Rep. 15, 33839 (2025). https://doi.org/10.1038/s41598-025-05241-4

29. Nagaosa, N., Tokura, Y.: Topological properties and dynamics of magnetic skyrmions. Nat. Nanotechnol. 8, 899–911 (2013). https://doi.org/10.1038/nnano.2013.243

30. Qi, S., Qiao, Z., Deng, X., Cubuk, E.D., Chen, H., Zhu, W., Kaxiras, E., Zhang, S.B., Xu, X., Zhang, Z.: High-Temperature Quantum Anomalous Hall Effect in *n–p* Codoped Topological Insulators. Phys. Rev. Lett. 117, 056804 (2016). https://doi.org/10.1103/PhysRevLett.117.056804

31. Qiao, S., Wang, L., Yang, L., Yang, W., Yan, S.: Bistable Oscillation via Limit-Cycle Bifurcation in Topological Magnetic Soliton Spring Oscillator. Adv. Funct. Mater. 36, e17797 (2026). https://doi.org/10.1002/adfm.202517797

32. Yamaguchi, T., Akashi, N., Nakajima, K., Kubota, H., Tsunegi, S., Taniguchi, T.: Step-like dependence of memory function on pulse width in spintronics reservoir computing. Sci. Rep. 10, 19536 (2020). https://doi.org/10.1038/s41598-020-76142-x

33. Soucaille, R., Garcia-Sanchez, F., Kim, J.-V., Devolder, T., Adam, J.-P.: Nonreciprocal flexural dynamics of Dzyaloshinskii domain walls. Phys. Rev. B 98, 054426 (2018). https://doi.org/10.1103/PhysRevB.98.054426

34. Thevenard, L., Gourdon, C., Haghgoo, S., Adam, J.-P., von Bardeleben, H.-J., Lemaître, A., Schoch, W., Thiaville, A.: Domain wall propagation in ferromagnetic semiconductors: Beyond the one-dimensional model. Phys. Rev. B 83, 245211 (2011). https://doi.org/10.1103/PhysRevB.83.245211

35. Winter, J.M.: Bloch Wall Excitation. Application to Nuclear Resonance in a Bloch Wall. Phys. Rev. 124, 452–459 (1961). https://doi.org/10.1103/PhysRev.124.452

36. Chen, J., Song, Y., Hirose, A.: Spintronic reservoir computing with interpretable nonlinearity. Phys. Rev. Res. 7, 013310 (2025). https://doi.org/10.1103/PhysRevResearch.7.013310

37. Youel, H., Prestwood, D., Lee, O., Wei, T., Stenning, K.D., Gartside, J.C., Branford, W.R., Everschor-Sitte, K., Kurebayashi, H.: PRCpy: A Python Package for Processing of Physical Reservoir Computing. arXiv:2410.18356 [preprint] (2024). https://doi.org/10.48550/arXiv.2410.18356

38. Namiki, W., Nishioka, D., Nomura, Y., Tsuchiya, T., Yamamoto, K., Terabe, K.: Iono–Magnonic Reservoir Computing With Chaotic Spin Wave Interference Manipulated by Ion-Gating. Adv. Sci. 12, 2411777 (2025). https://doi.org/10.1002/advs.202411777

39. Yamaguchi, A., Ono, T., Nasu, S., Miyake, K., Mibu, K., Shinjo, T.: Real-Space Observation of Current-Driven Domain Wall Motion in Submicron Magnetic Wires. Phys. Rev. Lett. 92, 077205 (2004). https://doi.org/10.1103/PhysRevLett.92.077205

40. Hayashi, M., Thomas, L., Moriya, R., Rettner, C., Parkin, S.S.P.: Current-Controlled Magnetic Domain-Wall Nanowire Shift Register. Science 320, 209–211 (2008). https://doi.org/10.1126/science.1154587

41. Emori, S., Bauer, U., Ahn, S.-M., Martinez, E., Beach, G.S.D.: Current-driven dynamics of chiral ferromagnetic domain walls. Nat. Mater. 12, 611–616 (2013). https://doi.org/10.1038/nmat3675

42. Parkin, S.S.P., Hayashi, M., Thomas, L.: Magnetic Domain-Wall Racetrack Memory. Science 320, 190–194 (2008). https://doi.org/10.1126/science.1145799

43. Pham, V.T., Sisodia, N., Di Manici, I., Urrestarazu-Larrañaga, J., Bairagi, K., Pelloux-Prayer, J., Guedas, R., Buda-Prejbeanu, L.D., Auffret, S., Locatelli, A., Menteş, T.O., Pizzini, S., Kumar, P., Finco, A., Jacques, V., Gaudin, G., Boulle, O.: Fast current-induced skyrmion motion in synthetic antiferromagnets. Science 384, 307–312 (2024). https://doi.org/10.1126/science.add5751

44. Woo, S., Litzius, K., Krüger, B., Im, M.-Y., Caretta, L., Richter, K., Mann, M., Krone, A., Reeve, R.M., Weigand, M., Agrawal, P., Lemesh, I., Mawass, M.-A., Fischer, P., Kläui, M., Beach, G.S.D.: Observation of room-temperature magnetic skyrmions and their current-driven dynamics in ultrathin metallic ferromagnets. Nat. Mater. 15, 501–506 (2016). https://doi.org/10.1038/nmat4593

45. Jiang, W., Zhang, X., Yu, G., Zhang, W., Wang, X., Jungfleisch, M.B., Pearson, J.E., Cheng, X., Heinonen, O., Wang, K.L., Zhou, Y., Hoffmann, A., te Velthuis, S.G.E.: Direct observation of the skyrmion Hall effect. Nat. Phys. 13, 162–169 (2017). https://doi.org/10.1038/nphys3883

46. Jiang, W., Upadhyaya, P., Zhang, W., Yu, G., Jungfleisch, M.B., Fradin, F.Y., Pearson, J.E., Tserkovnyak, Y., Wang, K.L., Heinonen, O., te Velthuis, S.G.E., Hoffmann, A.: Blowing magnetic skyrmion bubbles. Science 349, 283–286 (2015). https://doi.org/10.1126/science.aaa1442

47. Vansteenkiste, A., Leliaert, J., Dvornik, M., Helsen, M., Garcia-Sanchez, F., Van Waeyenberge, B.: The design and verification of MuMax3. AIP Adv. 4, 107133 (2014). https://doi.org/10.1063/1.4899186

# Statements and Declarations

## Funding

This work was financially supported by the National Key Research and Development Program of China (Grant No. 2023YFA1406604), the National Natural Science Foundation of China (Grant No. 12334006), the Fundamental Research Program of Shanxi Province (Grant Nos. 202403021222339 and 202403021222342) and the Science and Technology Innovation Program of Higher Education Institute in Shanxi Province (Grant Nos. 2021L501 and 2024L343).

## Competing interests

The authors declare that they have no competing interests.

## Author contributions

**Conceptualization** Shizhu Qiao.

**Methodology** Shizhu Qiao.

**Investigation** Shizhu Qiao, Shishen Yan.

**Visualization** Shizhu Qiao, Liang Wang, Le Yang, Wenjia Yang.

**Supervision** Shizhu Qiao, Yufeng Tian, Lihui Bai, Shishen Yan.

**Writing—original draft** Shizhu Qiao, Shishen Yan.

**Writing—review & editing** Shizhu Qiao, Liang Wang, Le Yang, Wenjia Yang, Yufeng Tian, Lihui Bai, Shishen Yan.

## Data and code availability

Processed predictions, averaged reservoir states and analysis code for three representative cases are available at https://github.com/DeweyQiao/paper_data-code/tree/main/02. Online Resource 1 describes the archive contents and analysis protocols. Further supporting data are available from the corresponding author upon reasonable request.

# **Supplementary Information** · Online Resource 1

# Current-controlled task-adaptive reservoir computing with topological magnetic soliton spring oscillators

**Shizhu Qiao**[1], **Liang Wang**[1], **Le Yang**[1], **Wenjia Yang**[1], **Yufeng Tian**[2], **Lihui Bai**[2], **Shishen Yan**[2]

[1] Department of Physics and Electronic Engineering, Jinzhong University, Jinzhong, China
[2] School of Physics, State Key Laboratory of Crystal Materials, Shandong University, Jinan, China

**Corresponding authors** Shizhu Qiao (qiaosz@jzxy.edu.cn) · Shishen Yan (shishenyan@sdu.edu.cn)

## Contents

## Source data and analysis code

The public repository contains processed data and Python scripts for three representative cases.

(1) SSO sine-to-square conversion at 0 K and 0.875/0.880 GHz.

(2) DWSO NARMA10 at 300 K and 7.3 GHz, averaging 512 thermal realizations.

(3) DWSO Mackey–Glass prediction at 300 K and 7.3 GHz, averaging 256 thermal realizations.

The archive includes analysis scripts, parameter metadata, a data manifest and numerical reference results.

https://github.com/DeweyQiao/paper_data-code/tree/main/02

The archived data comprise processed predictions and averaged reservoir states for these cases, rather than the complete set of raw micromagnetic outputs.

# S1 Reduced Thiele model and dynamical diagnostics

## S1.1 Reconstruction of the free-release acceleration

**Current preparation and free release.** Independent 0 K simulations used the same 1 nm discretization as the main calculations and loaded relaxed centered OVFs. A constant current density of $4.0 \times 10^{11}$ A $m^{-2}$ was applied to the SSO for 0.275 ns and $1.1 \times 10^{12}$ A $m^{-2}$ to the DWSO for 0.300 ns, producing displacement magnitudes of 40 and 50 nm, respectively. The current and damping were then set to $j = 0$ and $\alpha = 0$ at 0 K before the first release frame was saved.

**Center extraction and acquisition.** For the SSO, the skyrmion center was evaluated separately in each synthetic-antiferromagnetic layer from the topological-charge-density-weighted position and the two layer positions were averaged. For the DWSO, $m_z(x,t)|_{y=L_y/2}$ was obtained by linear interpolation between the two cell-center rows bracketing the physical midline; the wall coordinate was then obtained from the single $m_z = 0$ crossing by interpolation between its adjacent $x$ cells. All positions were referenced to the corresponding frozen zero-current center. The SSO release was recorded for 4.0 ns at 5 ps intervals (801 unique frames), and the DWSO release for 6.0 ns at 10 ps intervals (601 frames).

**Global Fourier representation.** Each center trajectory was fitted by a Fourier series in recorded time and differentiated analytically twice. Figures 3(c) and 3(d) plot the original signed center acceleration against the excursion magnitude.

## S1.2 Amplitude scans

Each numerical Thiele trajectory starts independently at $q = \dot{q} = 0$ with zero initial sine-drive phase in Fig.2. Both oscillators are evolved for 1000 warm-up cycles, followed by 50 recorded cycles at 400 samples per cycle. Integration uses LSODA with relative tolerance $2 \times 10^{-11}$, absolute tolerances $10^{-11}$ nm and $10^{-10}$ nm $ns^{-1}$ for displacement and velocity, respectively, and maximum step $T/160$, where $T = 1/f$. The amplitude is $[\max(q) - \min(q)]/2$ over the recorded trajectory. For the SSO, the frequency scan covers 0.60–1.50 GHz at $j_0 = 1.0 \times 10^{11}$ A $m^{-2}$ (103 points), and the current scan covers $(0.50–2.00) \times 10^{11}$ A $m^{-2}$ at $f = 1$ GHz (168 points), with local refinement near the amplitude transitions. For the DWSO, the frequency scan covers 0.25–2.00 GHz in 0.01 GHz increments at $j_0 = 4.0 \times 10^{11}$ A $m^{-2}$; the current scan covers $(2.00–5.50) \times 10^{11}$ A $m^{-2}$ in increments of $0.01 \times 10^{11}$ A $m^{-2}$ at $f = 1$ GHz.

## S1.3 Representative center trajectories

Figure S1 compares representative center trajectories from the Thiele model and micromagnetic simulations over ten post-transient drive cycles. It illustrates regular large- and small-amplitude oscillations, the intermediate micromagnetic DWSO response, and low-frequency irregular motion.

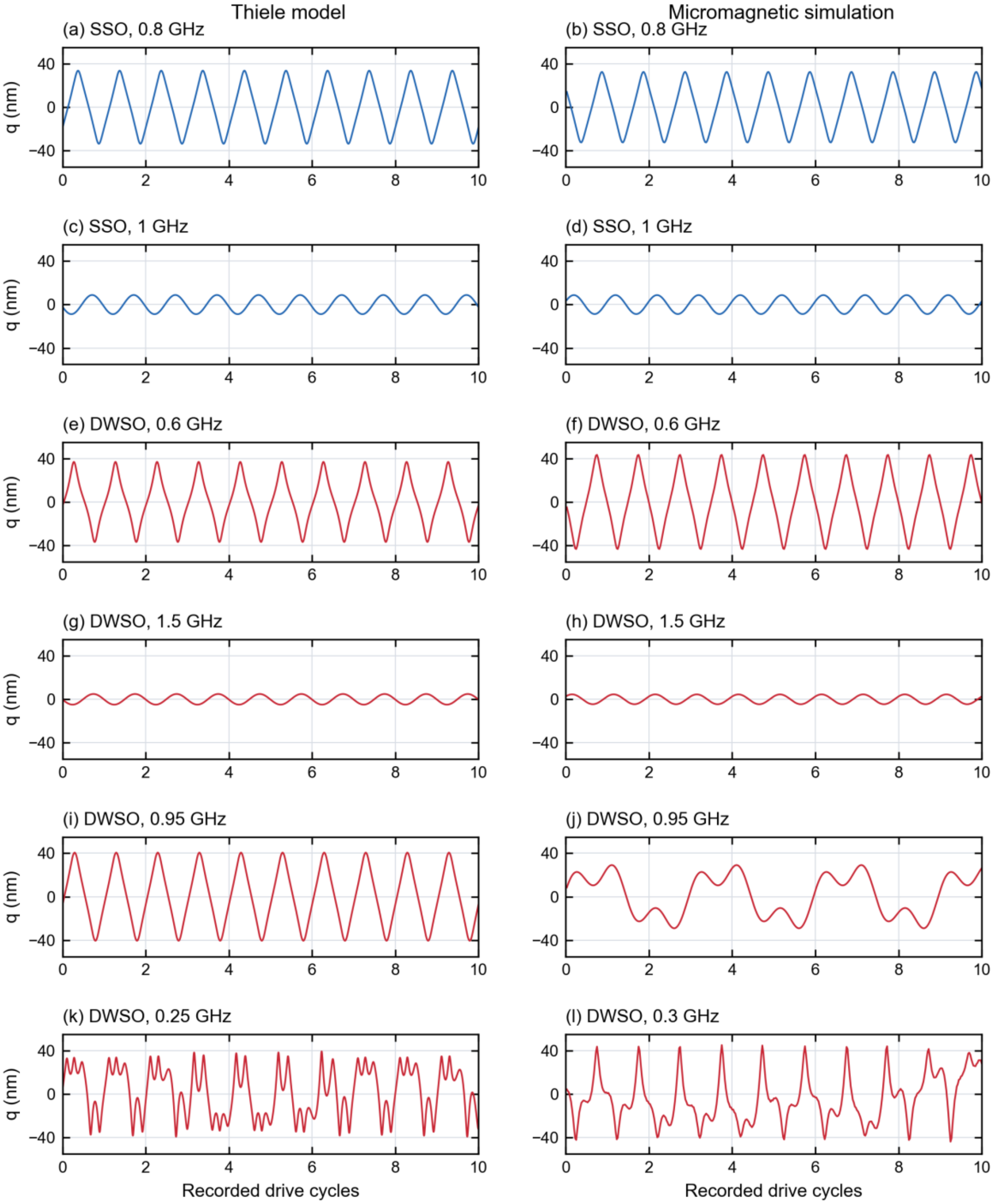

**Fig. S1** Representative center trajectories from the reduced Thiele model (left) and micromagnetic simulations (right). (a–d) Regular SSO large- and small-amplitude responses at 0.8 and 1 GHz. (e–h) Regular DWSO responses at 0.6 and 1.5 GHz. (i, j) At 0.95 GHz, the DWSO model retains a large periodic excursion while micromagnetics gives an intermediate-amplitude multicycle response. (k, l) The DWSO model at 0.25 GHz has independent Lyapunov evidence for chaos (Fig. S5); the micromagnetic record at 0.30 GHz shows irregular modulation. Each panel shows ten recorded drive periods with its own time origin. Current amplitudes are $1.0 \times 10^{11}$ A $m^{-2}$ for the SSO and $4.0 \times 10^{11}$ A $m^{-2}$ for the DWSO

## S1.4 Coexisting DWSO periodic responses

Within the reduced Thiele model, Fig. S2 compares independent starts from rest with increasing- and decreasing-parameter continuation near the DWSO amplitude transitions. The frequency range is 1.05–1.30 GHz at $j_0 = 4.0 \times 10^{11}$ A $m^{-2}$, and the current range is $(2.60–3.40) \times 10^{11}$ A $m^{-2}$ at $f = 1$ GHz. In continuation, the final position and velocity at a fixed drive phase are carried into the next parameter point; each point uses 1000 warm-up and 50 recorded cycles.

Stable SAO and LAO responses coexist throughout the tested windows, as confirmed by periodic-orbit closure and negative largest response Lyapunov exponents (S1.6). Continuation follows smooth branches despite the repeated switches obtained from independent zero-state starts. The representative trajectories illustrate these coexisting responses. These tests support preparation-dependent attractor selection within the model; they do not locate the branch stability boundaries.

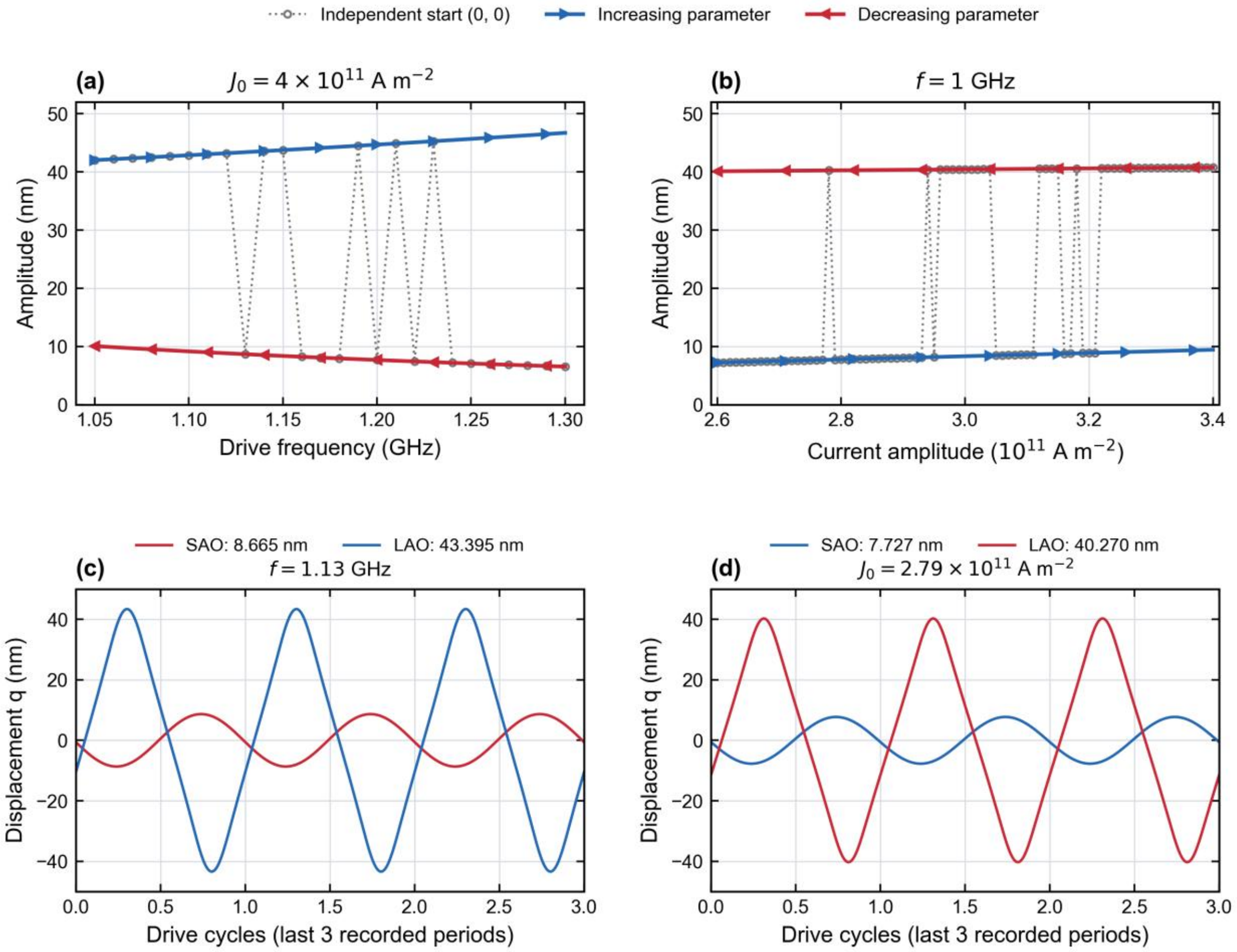

**Fig. S2** Coexisting DWSO periodic responses near the amplitude transitions. (a) Frequency scan at $j_0 = 4.0 \times 10^{11}$ A $m^{-2}$. (b) Current scan at $f = 1$ GHz. Grey dotted curves show independent starts from rest; blue and red markers show increasing- and decreasing-parameter continuation, respectively. (c, d) The final three recorded periods of coexisting SAO and LAO responses (LAO: blue in (c), red in (d)) at 1.13 GHz and $2.79 \times 10^{11}$ A $m^{-2}$. Each point uses 1000 warm-up and 50 recorded cycles

Figure S3 tests micromagnetic current-history dependence at 0 K and $f = 1$ GHz using the same material, geometry, and 1 nm mesh as Fig. 2(d). Each path begins from the same relaxed wall configuration. The initial current is applied for 50 warm-up cycles, followed by ten recorded cycles. Each subsequent current is applied and recorded for 20 cycles, retaining the full magnetization state and continuous drive phase at each switch.

At the three common sampled currents, $(4.4625, 4.4750, \text{and } 4.4875) \times 10^{11}$ A $m^{-2}$, the paths retain distinct responses with small, intermediate, and large amplitudes. At $j_0 = 4.4750 \times 10^{11}$ A $m^{-2}$, the half peak-to-peak excursions over the last five cycles are 11.60, 30.53, and 48.28 nm, respectively. The intermediate waveform repeats over three drive periods. This micromagnetic finite-duration persistence supports tristability within the tested window.

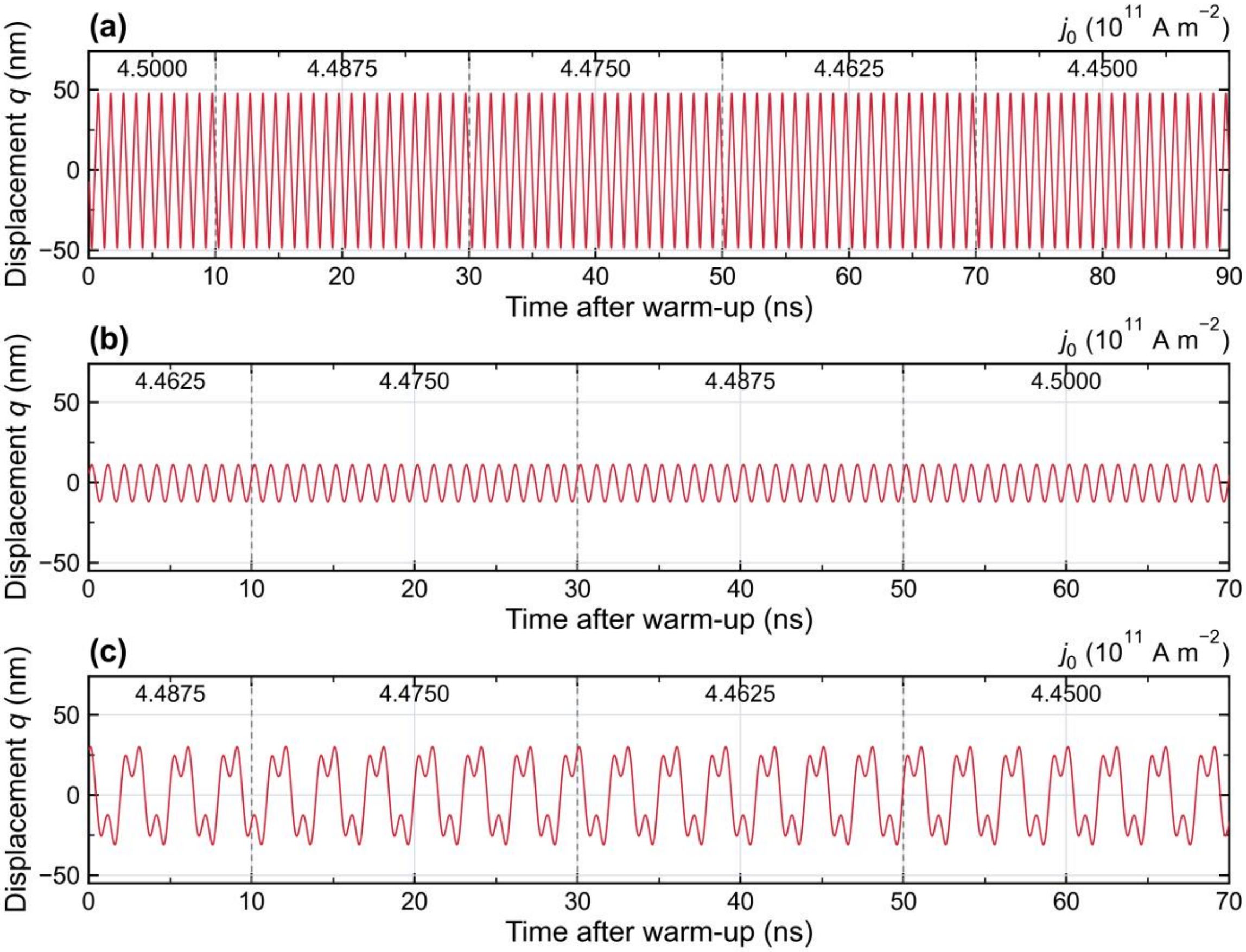

**Fig. S3** Micromagnetic DWSO center trajectories during continuous current scans at 0 K and $f = 1$ GHz. The current sequences, in units of $10^{11}$ A m$^{-2}$, are (a) 4.5000 → 4.4875 → 4.4750 → 4.4625 → 4.4500, (b) 4.4625 → 4.4750 → 4.4875 → 4.5000, and (c) 4.4875 → 4.4750 → 4.4625 → 4.4500. Numbers above the traces give the current amplitude; vertical dashed lines mark changes of current. Time is measured from the end of the initial 50-cycle warm-up. The large-, small-, and intermediate-amplitude responses persist along paths (a), (b), and (c), respectively

## S1.5 Finite-record recurrence

Figure S4 classifies recurrence over the 50-cycle records after 1000 warm-up cycles. Waveforms separated by $m$ drive periods are compared at the same phase. The smallest $m = 1, \ldots, 12$ for which the RMS difference, normalized by the standard deviation of the full record, falls below $10^{-5}$ defines the candidate period $m\mathrm{T}$. Records that do not meet this criterion are labeled unresolved.

All 103 sampled SSO frequencies show single-period recurrence. The DWSO scan contains 147 single-period, 19 multiperiod and ten unresolved responses, with the latter two groups confined to the low-frequency range. This finite-record test identifies recurrent waveforms; unresolved behavior alone does not establish chaos. Independent Lyapunov diagnostics are provided in S1.6.

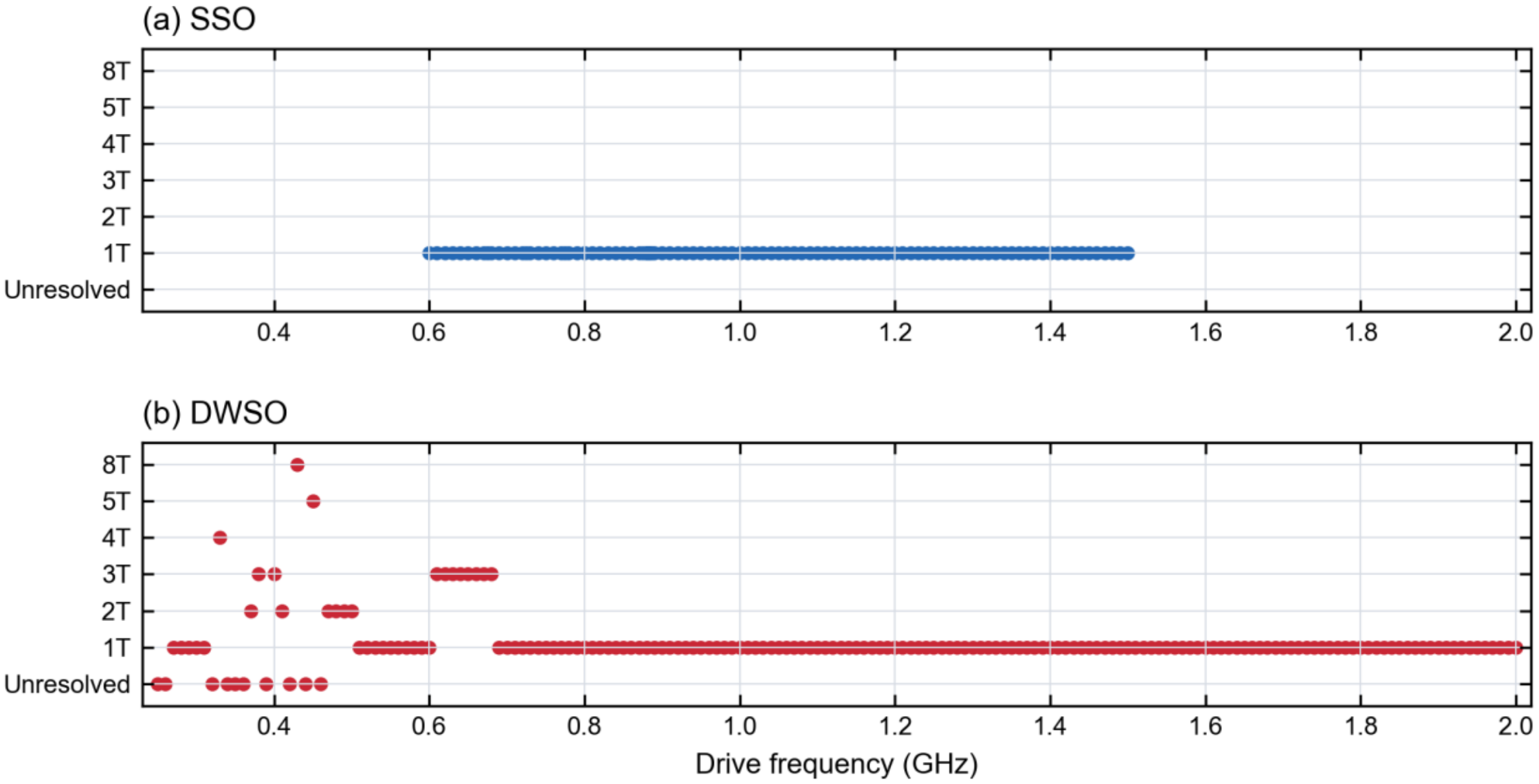

**Fig. S4** Finite-record recurrence in the Thiele frequency scans. (a) SSO at $j_0 = 1.0 \times 10^{11}$ A $m^{-2}$, 103 frequencies. (b) DWSO at $j_0 = 4.0 \times 10^{11}$ A $m^{-2}$, 176 frequencies. Labels indicate the smallest recurrence lag satisfying the normalized RMS threshold of $10^{-5}$. “Unresolved” indicates that none of the tested lags from 1T to 12T meets the criterion

## S1.6 Lyapunov exponents and stroboscopic sections

The response Lyapunov exponents are calculated by evolving two perturbation vectors together with the Thiele trajectory at fixed external drive phase. For $v = \dot{q}$, the variational equation is

$$\frac{\mathrm{d}}{\mathrm{d}t}\delta y = A(t)\delta y, \; A(t) = \begin{pmatrix} 0 & 1 \\ -R'(q(t)) & -\Gamma \end{pmatrix}, \tag{S1}$$

where $\delta y = (\delta q, \delta v)^{\mathrm{T}}$. After 1000 trajectory warm-up cycles and 100 tangent-alignment cycles, QR orthonormalization is performed once per drive period for 2000 measured cycles. The finite-time exponents are

$$\lambda_i(N) = \frac{1}{NT}\sum_{k=1}^{N} \ln|r_{k,ii}|. \tag{S2}$$

Here $T = 1/f$, $N$ is the number of measured periods, and $r_{k,ii}$ is the positive ith diagonal entry of the triangular factor at the kth QR step. The index $i = 1, 2$ labels the two orthonormalized perturbation directions and the corresponding response exponents. The reported $\lambda_{\mathrm{max}}$ is the larger response exponent; the neutral exponent associated with the external drive phase is excluded. Poincaré sections sample $(q, v)$ once per drive period at $\omega t$ mod $2\pi = 0$.

Numerical convergence was checked by tightening the integration tolerances and reducing the maximum step from $T/80$ to $T/160$. The refined exponents satisfy $\lambda_1 + \lambda_2 = -\Gamma$ to within $10^{-10}$ $ns^{-1}$.

At 0.25 GHz, the SSO has a negative largest response Lyapunov exponent of $-0.752$ $ns^{-1}$ and a single-point Poincaré section. The DWSO instead gives $\lambda_{\mathrm{max}} \approx +0.0651$ $ns^{-1}$ and a bounded, nonperiodic section (Fig. S5). Its positive exponent persists under numerical refinement and remains positive in all eight 250-cycle blocks, supporting chaos in the reduced model.

At 0.6 GHz, the DWSO has $\lambda_{\mathrm{max}} = -0.235$ $ns^{-1}$ and a single-point section, identifying a stable period-one response (Fig. S6). The negative periodic-response values quoted here are calculated from the one-period tangent maps; finite-time QR estimates converge toward them.

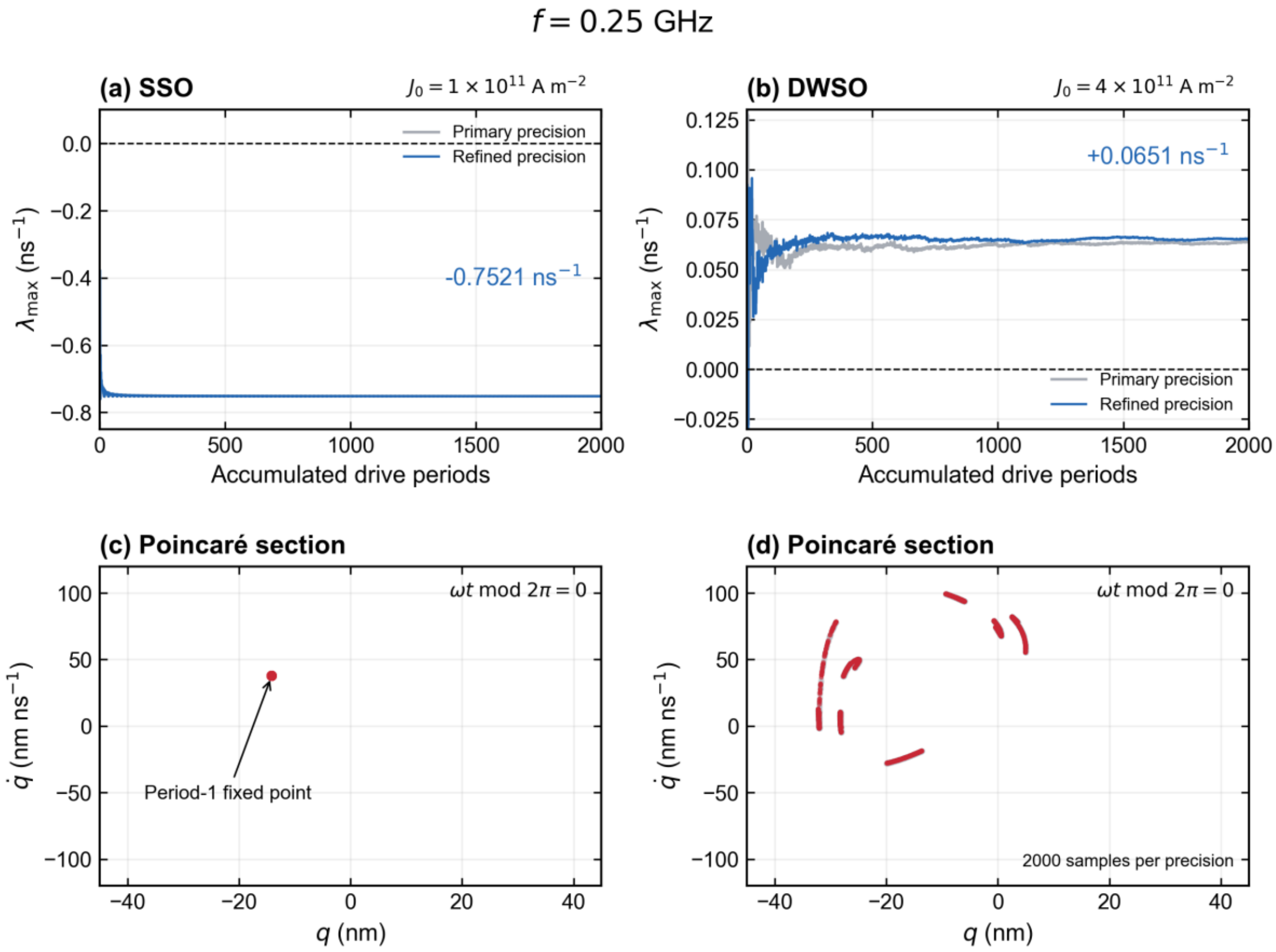

**Fig. S5** Response Lyapunov exponents and Poincaré sections at $f = 0.25$ GHz. (a, b) Accumulated QR estimates at primary and refined integration precision for the SSO and DWSO, respectively. In (a), the curves for primary and refined precision overlap at the plotted scale. The SSO asymptotic exponent is $-0.7523$ ns$^{-1}$; the refined DWSO estimate is $+0.0651$ ns$^{-1}$. (c, d) Corresponding fixed-phase sections with 2000 samples. The current amplitudes are $j_0 = 1.0 \times 10^{11}$ A m$^{-2}$ for the SSO and $4.0 \times 10^{11}$ A m$^{-2}$ for the DWSO

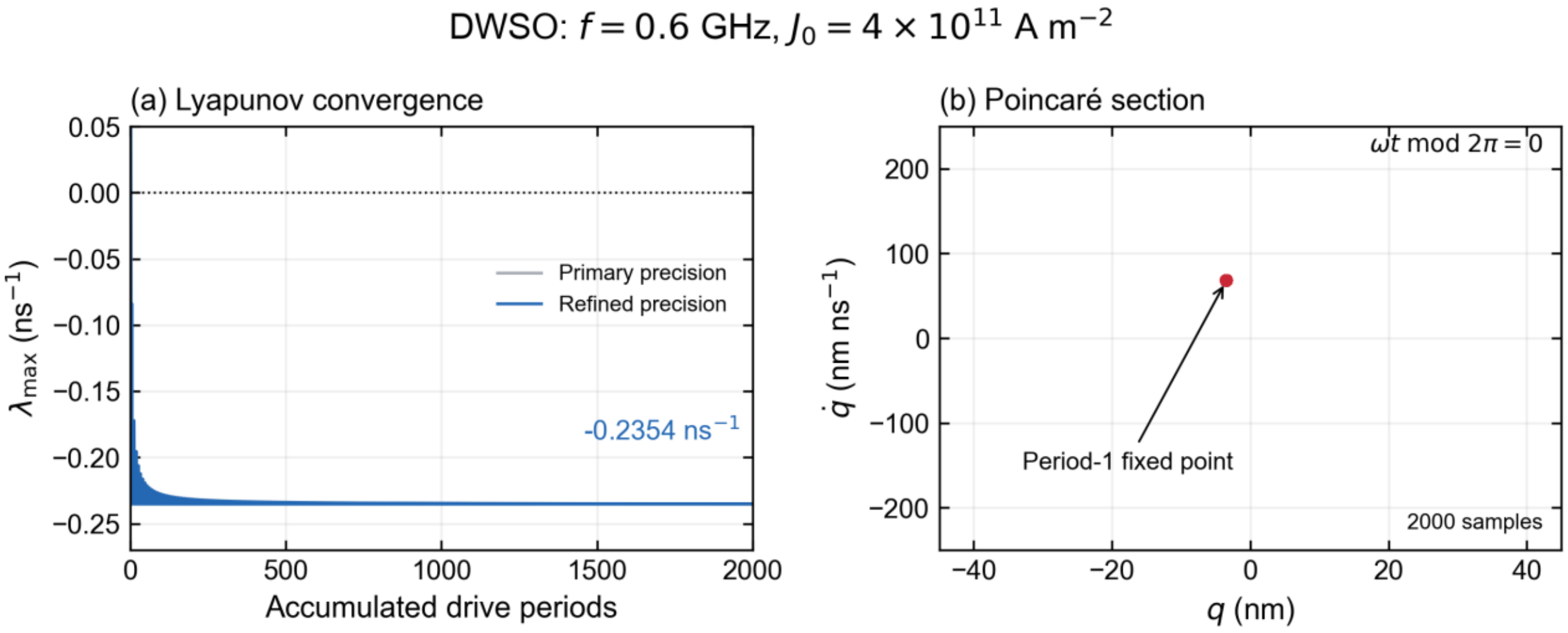

**Fig. S6** Stable DWSO response at $f = 0.6$ GHz and $j_0 = 4.0 \times 10^{11}$ A m$^{-2}$. (a) The largest finite-time response Lyapunov estimate approaches the asymptotic value $-0.2354$ ns$^{-1}$ obtained from the one-period tangent map. The curves for primary and refined precision in (a) overlap at the plotted scale. (b) The 2000 fixed-phase samples collapse to a single point. The calculation protocol is the same as in Fig. S5

# S2 DWSO irregularity and signal-conversion error

The large-amplitude DWSO diagnostic in Fig. S7 was performed to determine why some large excursions yield poor conversion. Let $x_{c,p}$ be the center position in cycle $c$ and phase $p$, and let $\bar{x}_p$ be the phase-locked ten-cycle template. The cycle-nonrepeatable variance fraction is

$$I = \sum_{c,p} \left(x_{c,p} - \bar{x}_p\right)^2 \Big/ \sum_{c,p} \left(x_{c,p} - \bar{x}\right)^2 \tag{S3}$$

Here $\bar{x}$ is the mean over all 400 samples, and $x_{c,p}$ is obtained from the layer-0 $m_z = 0$ crossing evaluated by linear interpolation along the physical midline. $I = 0$ denotes an exactly repeated phase-locked trajectory, while nonzero $I$ quantifies cycle-dependent phase, amplitude or waveform modulation.

The global center half-range $A = [\max(x_{c,p}) - \min(x_{c,p})]/2$ was used only to select the 23 states with $A \geq 40$ nm. For visualization, clean test MSE $\leq 10^{-6}$ was labeled good, MSE $\geq 10^{-3}$ was labeled poor and the remaining point intermediate; the thresholds were not optimized against $I$. The resulting groups contained 14 good, 8 poor and 1 intermediate point. Good states had $I = 1.64 \times 10^{-13}$–$1.25 \times 10^{-5}$, whereas poor states had $I = 1.33 \times 10^{-2}$–$0.169$. Across all 23 states, Spearman $\rho$ between $I$ and $\log_{10}(\text{MSE})$ was 0.970 (nominal $p = 1.98 \times 10^{-14}$), while the association with center-trajectory total harmonic distortion was weak ($\rho = -0.291$, nominal $p = 0.179$).

Conversion uses the complete $m_x$ field, whereas $I$ is calculated from one scalar wall coordinate; neighboring deterministic frequency points are also not statistically independent repetitions. The nominal $p$ values are therefore descriptive measures of ordering within this dataset.

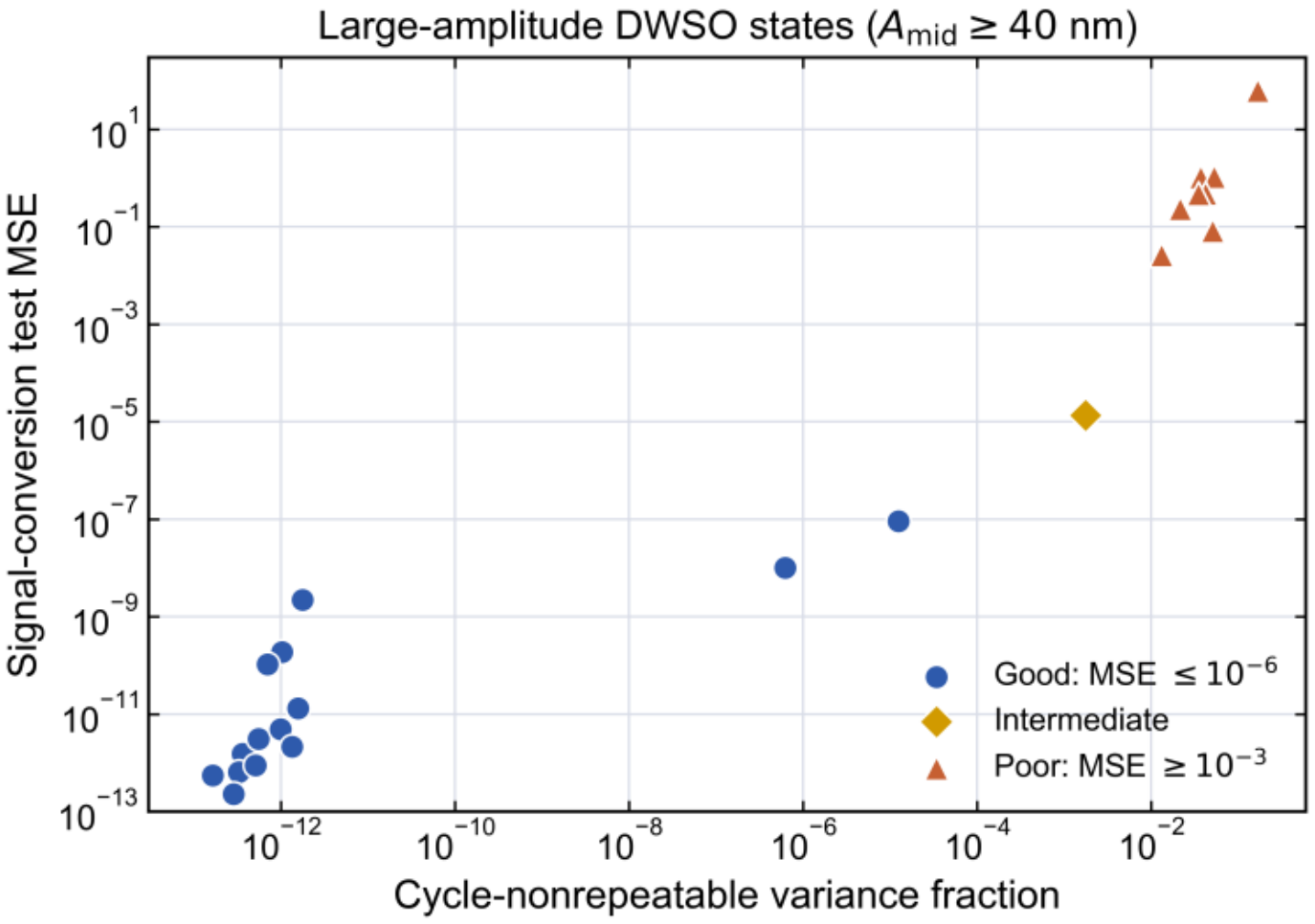

**Fig. S7** Conversion error of large-amplitude DWSO states versus cycle-to-cycle irregularity. Clean sine-to-square test MSE is plotted against the cycle-nonrepeatable variance fraction $I$ for the 23 deterministic 0 K DWSO points with center half-range $A \geq 40$ nm. Blue circles, gold diamonds and orange triangles denote descriptive good (MSE $\leq 10^{-6}$), intermediate and poor (MSE $\geq 10^{-3}$) groups. The Spearman association between $I$ and $\log_{10}(\text{MSE})$ is $\rho = 0.970$. The plotted label $A_{mid}$ denotes the center half-range extracted at the physical midline

# S3 Computational-resource metrics

## S3.1 Three complementary nonlinearity estimators

All three 0 K NL estimators use the same protocol at each operating point: 400 post-transient frames comprising ten sine drive cycles sampled at 40 equally spaced phases. The state is the complete $128 \times 64$ $m_x$ field in layer 0, giving 8192 spatial channels. The metrics differ in the reference model and in how channels are aggregated; they are complementary rather than interchangeable estimates of an intrinsic material constant.

### S3.1.1 Phase-aligned coherent Fourier NL

For channel $j$ sampled at phase $p$ of cycle $c$, drive-phase alignment first forms the ten-cycle mean:

$$\bar{m}_{p,j} = C^{-1} \sum_c m_{c,p,j} \tag{S4}$$

The phase mean is removed from this cycle mean to exclude coherent DC power, and a one-sided real Fourier transform over 40 phase samples gives coherent power $P_{j,n}$ at harmonics $n = 1, \ldots, 20$. The plotted power-weighted metric is

$$\mathrm{NL_F} = \frac{\sum_j \sum_{n=2}^{20} P_{j,n}}{\sum_j \sum_{n=1}^{20} P_{j,n}} \tag{S5}$$

Channels are retained when their coherent AC power exceeds max($10^{-16}$, $10^{-12}$ times the largest channel power); all 8192 channels pass this test in the locked 0 K low-frequency tables. The residual between an individual cycle and the phase-locked cycle mean is analyzed separately as the cycle-incoherent fraction and never enters $\mathrm{NL_F}$. Coherent Fourier NL is designed to count only harmonic distortion that is phase locked to one drive period; components not locked to that period are not interpreted as $\mathrm{NL_F}$ and instead contribute, to the extent resolved by the ten-cycle record, to the incoherent fraction.

The power-weighted cycle-incoherent fraction is the cycle-to-cycle residual power divided by the total dynamic power, with both quantities summed over all spatial channels:

$$F_{\mathrm{inc}} = \frac{\sum_j \left\langle \left(m_{c,p,j} - \bar{m}_{p,j}\right)^2 \right\rangle_{c,p}}{\sum_j \left\langle \left(m_{c,p,j} - \bar{m}_j\right)^2 \right\rangle_{c,p}} \tag{S6}$$

where $\bar{m}_{p,j} = \frac{1}{C} \sum_c m_{c,p,j}$, $\bar{m}_j = \frac{1}{CP} \sum_{c,p} m_{c,p,j}$. For the present record, $C = 10$ and $P = 40$, giving $CP = 400$ frames.

### S3.1.2 PRCpy-compatible equal-channel NL

The second estimator follows the PRC*py* estimator-capacity convention through a vectorized reproduction. A 25-sample input-history vector with an intercept is used:

$$h_t = [1, u_{t-24}, \ldots, u_t] \tag{S7}$$

Zeros are prepended before the beginning of the record. The first 300 frames are used for chronological training and the final 100 for testing. For every channel $j$, ordinary least squares implemented by `numpy.linalg.lstsq` estimates

$$\hat{x}_{j,t} = h_t \beta_j \tag{S8}$$

The channel linearity is

$$L_j = \frac{\mathrm{Cov_{test}}\left(x_j, \hat{x}_j\right)^2}{\mathrm{Var_{all}}\left(x_j\right) \mathrm{Var_{test}}\left(\hat{x}_j\right)} \tag{S9}$$

The equal-channel aggregate is

$$\mathrm{NL_{PRC}} = 1 - |V|^{-1} \sum_{j \in V} L_j \tag{S10}$$

Here $V$ denotes the set of valid output channels and $|V|$ its cardinality. This $L_j$ is not the conventional test-set $R^2$ because its denominator combines full-record output variance with test-prediction variance. A finite-sample channel value can therefore exceed one; the implementation records such channels and does not clip $L_j$. The plotted aggregate remains within [0,1]. Because every finite channel is weighted equally, low-variance channels can influence NL as strongly as channels carrying a large magnetic response.

### S3.1.3 Variance-weighted PRCpy-compatible NL

The third estimator uses the identical input history, split, regression and channel linearities $L_j$, but changes only the spatial aggregation. The full-record channel variance is

$$W_j = \mathrm{Var}_{\mathrm{all}}\left(x_j\right) \tag{S11}$$

The variance-weighted estimator is

$$\mathrm{NL}_{\mathrm{VW}} = 1 - \frac{\sum_{j \in V} W_j L_j}{\sum_{j \in V} W_j} \tag{S12}$$

Variance weighting suppresses the leverage of nearly stationary channels and is consequently closer to a total-signal-energy view than the equal-channel mean. It does not, however, separate deterministic nonlinearity from irregularity or noise: any response that the finite linear input-history model fails to predict contributes to both regression-based NL values.

## S3.2 Linear memory capacity

The 0 K LMC input is $u_n \sim U[-1,1]$ with $N = 500$ and current $J_n = J_0(1 + 0.1\, u_n)$, where $J_0$ is $1.0 \times 10^{11}$ A $m^{-2}$ for the SSO and $4.0 \times 10^{11}$ A $m^{-2}$ for the DWSO. One carrier period represents one input symbol. After 50 warm-up periods, eight phase-resolved layer-0 full-resolution $m_z$ maps ($64 \times 128$) are concatenated to 65,536 features per symbol.

After a 100-symbol washout, 400 rows are divided chronologically into 240 training, 60 validation and 60 test rows, with 20-row purge gaps at both boundaries. Standardization uses training rows only and removes columns with standard deviation at or below $10^{-7}$. Linear ridge regularization is selected on the validation set from 29 half-decade values spanning $10^{-10}$–$10^{4}$. For each delay $k = 1, \ldots, K$, the readout reconstructs $u(n-k)$; the held-out capacity is summed to $K = 60$ for the displayed curves in Figs. 3(e) and 3(f):

$$\mathrm{LMC} = \sum_{k=1}^{K} \mathrm{corr}\left(u(n-k), \hat{u}(n-k)\right)^2 \tag{S13}$$

## S3.3 Parity-check capacity

0 K PCC uses $N = 500$ binary inputs $q_n \in \{-1,+1\}$, the same device currents, 10% relative current modulation, one cycle per symbol, eight phase-resolved layer-0 full-resolution $m_z$ maps, chronological 240/60/60 split, 20-row purge gaps, training-only standardization and validation-selected linear ridge grid as LMC. Figures 3(g) and 3(h) display one input realization per device: seed 20260708 for the SSO and seed 202611071 for the DWSO.

For order $k$, the target is the product of the current and preceding $k - 1$ inputs. The plotted nontrivial capacity is

$$\mathrm{PCC} = \sum_{k=2}^{20} \max\left[{R^2}_{\mathrm{test},k}, 0\right] \tag{S14}$$

Here ${R^2}_{\mathrm{test},k} = 1 - \frac{\sum_{n \in \mathcal{T}} (p_k(n) - \hat{p}_k(n))^2}{\sum_{n \in \mathcal{T}} \left(p_k(n) - \bar{p}_{k,\mathcal{T}}\right)^2}$, where $p_k(n)$ is the order-$k$ parity target, $\hat{p}_k(n)$ is the prediction of its separately trained linear ridge readout, $\mathcal{T}$ is the held-out test-index set, and $\bar{p}_{k,\mathcal{T}}$ is the mean of the test targets. Negative values of ${R^2}_{\mathrm{test},k}$ contribute zero in Eq. (S14). The $k = 1$ term is excluded because it directly reconstructs the current input.

# S4 Current-driven reservoir-computing benchmarks

## S4.1 Sine-to-square waveform conversion

For sine-to-square conversion, the sinusoidal current carrier served as the periodic input and a binary square waveform as the target. After the initial transient, ten carrier cycles were retained at 40 uniformly spaced phases per cycle. Baseline current-density amplitudes were $1.0 \times 10^{11}$ A $m^{-2}$ for the SSO and $4.0 \times 10^{11}$ A $m^{-2}$ for the DWSO.

Each frame constituted one regression sample. The reservoir state was the complete layer-0 $m_x$ map on the $128 \times 64$ mesh, flattened to 8192 features. The 400 chronological samples were divided into the first 280 for training and the final 120 for testing. A ridge readout with intercept and fixed $\alpha = 10^{-6}$ was fitted, and test MSE was the mean squared error over the 120 held-out states.

Figures 4(a) and 4(b) display three protocol-resolved series at each operating frequency. Clean (C→C) denotes clean training and clean testing and is one deterministic 0 K result. In C→N, the clean-trained readout is held fixed and evaluated after zero-mean Gaussian noise is added independently to every saved dimensionless $m_x$ test feature. In N→N, a new readout is fitted for each independently perturbed training set and evaluated on a separately perturbed test set. The displayed noise level is $\sigma = 10^{-3}$. At a given frequency and repetition index, C→N and N→N share the same test-noise realization, whereas the N→N training and test perturbations are independent. For each noisy protocol, the plotted curve is the arithmetic mean over 30 independent noise repetitions.

## S4.2 Mackey–Glass prediction with fixed $m_z$, eight phases and $8 \times 8$ pooling

The Mackey–Glass series obeys

$$\frac{dx}{dt} = \frac{\beta x(t-\tau)}{1+x(t-\tau)^n} - \gamma x(t) \tag{S15}$$

with $\beta = 0.2$, $\gamma = 0.1$, $n = 10$, $\tau = 21$, integration step $\Delta t = 0.2$ and constant initial history $x = 1.2$. The slice $x[1000:5000]$ is normalized to [0,1], yielding $N = 4000$ symbols $x_n$. The centered input and applied current are

$$d_n = 2x_n - 1, \quad J_n = J_0(1 + 0.45d_n) \tag{S16}$$

Here $J_0 = 1.0 \times 10^{11}$ A $m^{-2}$ for the SSO and $4.0 \times 10^{11}$ A $m^{-2}$ for the DWSO. One carrier cycle represents one symbol, sampled at eight phases. Both devices use layer-0 $m_z$ only. Every $64 \times 128$ phase map is reduced by a non-overlapping $8 \times 8$ arithmetic mean to $8 \times 16$ nodes; concatenating eight phases gives 1024 features per symbol.

The state after symbol $n$ is paired with the target

$$x_{n+50}, \quad 50\Delta t = 50 \times 0.2 = 10 \tag{S17}$$

Thus, 50 numerical integration steps correspond to 10 Mackey–Glass time units. The common interval $n = 169, \ldots, 3949$ supplies 3781 rows: 2268 training, 706 validation and 707 sealed-test rows, with 50 purged rows at each split boundary. Feature means and standard deviations are computed from training rows only; inactive or nonfinite columns and columns with standard deviation at or below $10^{-7}$ are removed.

## S4.3 $N = 4000$ NARMA10 with fixed $m_z$, eight phases and $8 \times 8$ pooling

Figures 4(e) and 4(f) show single input realizations with seeds 20260713 for the SSO and 20260710 for the DWSO, respectively. For each seed, $u_n \sim U[0,0.5]$, and the target sequence is generated from zero initial values by

$$y_{n+1} = 0.3y_n + 0.05y_n \sum_{i=0}^{9} y_{n-i} + 1.5u_{n-9}u_n + 0.1 \tag{S18}$$

The centered input and applied current are

$$d_n = 4u_n - 1, \quad J_n = J_0(1 + 0.6d_n) \tag{S19}$$

Here $J_0 = 1.0 \times 10^{11}$ A m$^{-2}$ for the SSO and $4.0 \times 10^{11}$ A m$^{-2}$ for the DWSO. One carrier cycle is applied per symbol, eight phases are recorded, and the state after symbol $n$ predicts the next NARMA10 target.

Both devices use layer-0 $m_z$ only. Each $64 \times 128$ phase map is mean-pooled over non-overlapping $8 \times 8$ blocks to 128 nodes, and eight phases are concatenated into 1024 features. The protocol therefore matches the MG spatial state definition but retains the NARMA10 target and split.

For $N = 4000$, valid targets begin after the order-10 initialization. After a 50-symbol washout, 3949 rows are divided into 2369 training, 780 validation and 780 held-out test rows, with ten purged rows at both split boundaries. Standardization uses training rows only and drops columns with standard deviation at or below $10^{-7}$.

The readout is strictly linear ridge regression with an intercept. Regularization is selected by minimum validation NMSE over 29 values from $10^{-10}$ to $10^{4}$, and test MSE is reported over the 780 untouched test rows. DWSO runs at 0.94, 1.0 and 1.3 GHz ended in wall annihilation and provide no characterized task error.

# S5 Finite-temperature dynamics and resource protocols

## S5.1 Stochastic dynamics and discretization at 300 K

At 300 K, the magnetization dynamics is integrated using the stochastic Landau–Lifshitz–Gilbert equation in an $H$-field convention:

$$dm_i/dt = -\frac{\gamma_0}{1+\alpha^2}\left[m_i \times \left(H_{\text{eff},i} + H_{\text{th},i}\right) + \alpha m_i \times \left\{m_i \times \left(H_{\text{eff},i} + H_{\text{th},i}\right)\right\}\right] + \tau_{\text{STT},i} \tag{S20}$$

Here $\gamma_0$ denotes $\mu_0$ times the magnitude of the electron gyromagnetic ratio, and all $H$ fields are expressed in A m$^{-1}$. This convention avoids mixing equations written for $B$ in tesla with those written for $H$ in A m$^{-1}$.

For discrete cells $i$ and $j$ and Cartesian components $\mu$ and $\nu$, the white-noise covariance is

$$\langle H_{\text{th},i\mu}(t) H_{\text{th},j\nu}(t') \rangle = \frac{2\alpha k_B T}{\mu_0 \gamma_0 M_s V_{\text{cell}}} \delta_{ij} \delta_{\mu\nu} \delta(t - t') \tag{S21}$$

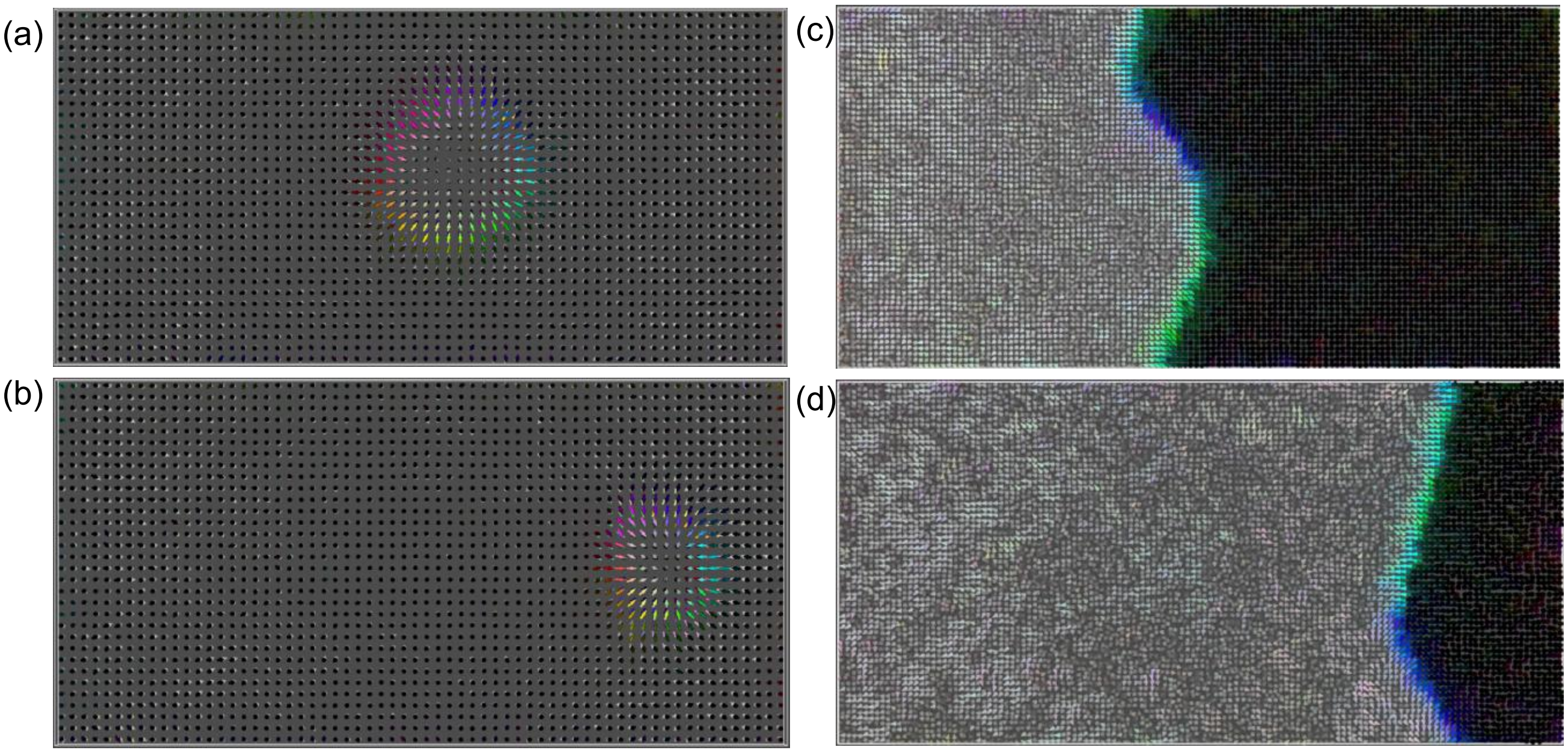

**Fig. S8** Discretization check for the $6 \times 6 \times 2$ nm$^3$ cells used at 300 K. The left column shows the SSO skyrmion and the right column the DWSO wall; the upper row is near the device center, and the lower row is the closest sampled approach to a boundary. The exchange length is approximately 12.2 nm for both devices, while DMI length $2A_{\text{ex}}/D$ is approximately 20 nm for the SSO and 50 nm for the DWSO. In each case, the strongest sampled rotation is resolved over multiple cells

For both devices, the 6 nm in-plane cell is smaller than the exchange length (approximately 12.2 nm for both devices). It is also smaller than the characteristic DMI length $2A_{\mathrm{ex}}/D$, approximately 20 nm for the SSO and 50 nm for the DWSO. Fig. S8 shows centered and boundary-adjacent states for both textures; the strongest sampled magnetic-moment rotations remain distributed over multiple cells.

## S5.2 Single-realization soliton-center trajectories

Figure S9 shows representative center trajectories for thermal seed 12345, matching the realization used in main-text Fig. 5(a,b). The SSO exhibits relatively repeatable oscillations below 1 GHz, where $\mathrm{NL_F}$ is comparatively high (approximately 0.73–0.83 over 0.5–0.9 GHz). At 1.5 and 1.7 GHz, cycle-dependent amplitude and center-offset variations become more pronounced, while $\mathrm{NL_F}$ decreases to approximately 0.51 and 0.55, respectively.

The DWSO center oscillations are unstable from cycle to cycle and exhibit drift across the inspected frequency range. These features prevent reliable extraction of a representative oscillation amplitude. Consequently, the field-based NL diagnostics cannot be explained from the center oscillations alone: they characterize the full spatial $m_x$ response rather than a stable longitudinal oscillation.

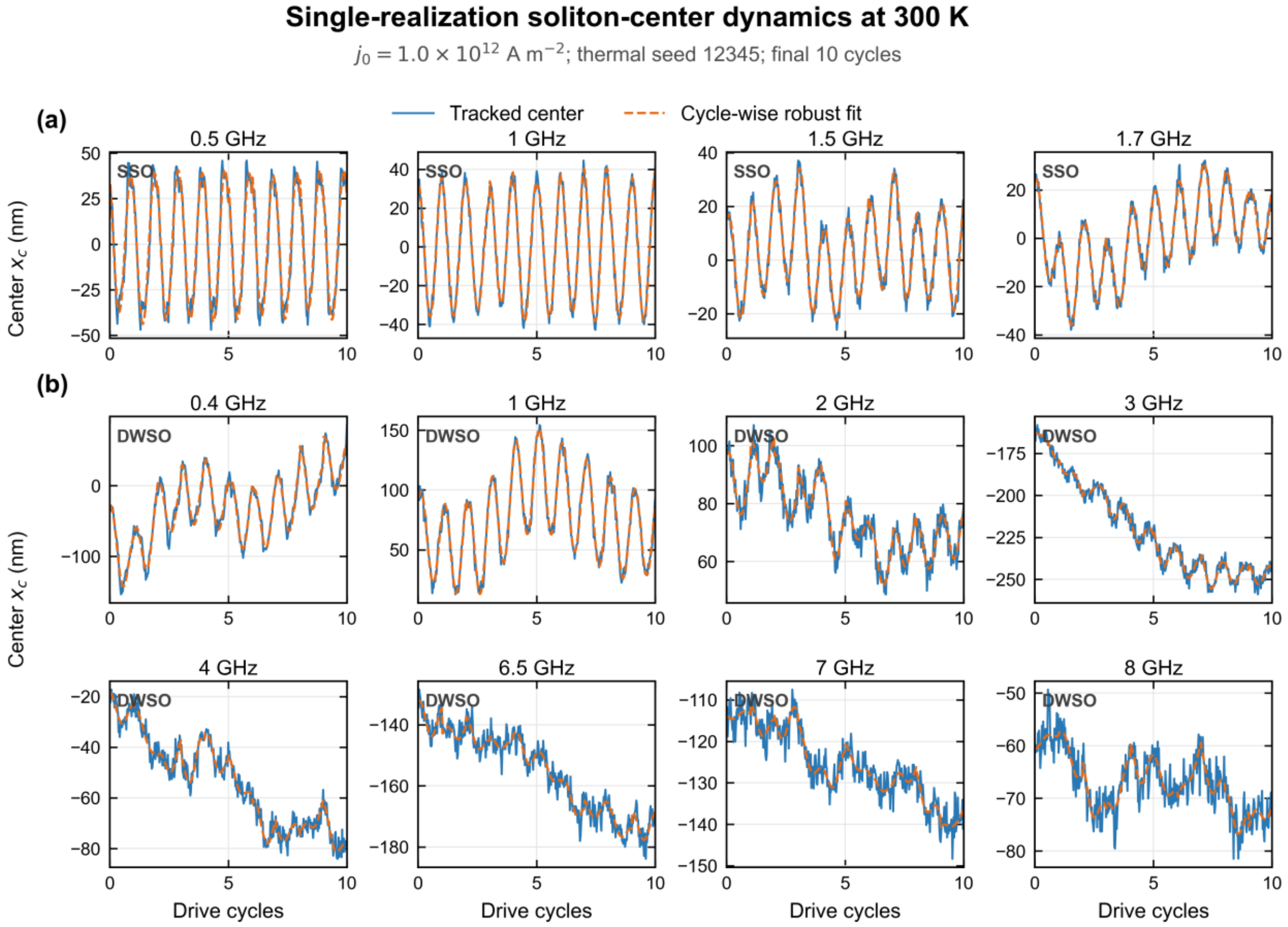

**Fig. S9** Single-realization soliton-center trajectories at 300 K for thermal seed 12345. (a) SSO combined SAF-layer topological-center $x$ coordinate at 0.5, 1.0, 1.5 and 1.7 GHz. (b) DWSO at 0.4, 1, 2, 3, 4, 6.5, 7 and 8 GHz. Blue curves are centers extracted from the individual realization over its final ten recorded cycles (40 phases per cycle); dashed orange curves are the cycle-wise Huber fundamental fits including an offset and linear drift. All panels use $j_0 = 1.0 \times 10^{12}$ A $m^{-2}$

### S5.3 Linear and parity memory protocols at 300 K

At 300 K, LMC and PCC each use $N = 4000$ and two paired input/thermal realizations. LMC uses $u_n \sim U[-1,1]$, PCC uses $q_n \in \{-1,+1\}$, and both modulate the current as $J_n = J_0(1 + 0.7s_n)$, with $s_n = u_n$ for LMC and $s_n = q_n$ for PCC. $J_0$ is $1.0 \times 10^{12}$ A $m^{-2}$ for the SSO and $7.0 \times 10^{12}$ A $m^{-2}$ for the DWSO. The task-specific anisotropy wells specified in the main-text Methods are retained. One carrier period represents one symbol, and eight phase-resolved full-resolution $m_z$ maps are concatenated per symbol.

After a 100-symbol washout, the 3900 remaining rows are split chronologically into 2340 training, 760 validation and 760 sealed-test rows, with 20-row purge gaps at both boundaries. Standardization uses training rows only and removes columns with standard deviation at or below $10^{-7}$. A strictly linear ridge readout with an intercept is selected on validation data from 29 half-decade values spanning $10^{-10}$–$10^{4}$. The reported 300 K LMC is $\mathrm{LMC} = \sum_{k=1}^{20} \mathrm{corr}\big(u(n-k), \hat{u}(n-k)\big)^2$. PCC uses the history-dependent parity target of Eq. (S14) and reports $\mathrm{PCC} = \sum_{k=2}^{20} \max\left[{R^2}_{\mathrm{test},k}, 0\right]$.

## S6 The 300 K parameter set evaluated at 0 K

To separate the room-temperature parameterization from stochastic thermal forcing, the 300 K material, geometry, mesh and task-specific anisotropy settings were also evaluated at $T = 0$ K. The periodic amplitude/NL scan retains the spatially uniform anisotropy used for the 300 K characterization, whereas the LMC and PCC protocols retain their task-specific anisotropy modulations. The resulting frequency dependence remains qualitatively similar to the resource redistribution in main-text Fig. 3: low-frequency operation supports larger amplitude and stronger nonlinear/parity resources, whereas linear memory is enhanced over a higher-frequency interval.

As indicated by the three NL measures in Figs. S10(a) and S10(b), the amplitude-dependent redistribution of the nonlinear response persists in the absence of a thermal field, although the transition frequencies and oscillation amplitudes depend on the parameter set. For a delay cutoff of $K = 100$, the LMC sweeps exhibit a broadly opposite frequency dependence, with higher frequencies favoring greater linear memory. Nonlinear memory, quantified by PCC, is instead concentrated at lower frequencies, reaching sampled maxima of 5.2 at 8 GHz for the SSO and 2.29 at 6.4 GHz for the DWSO. These control calculations qualitatively reproduce the resource redistribution obtained using the main-text 0 K parameter set (Fig. 3).

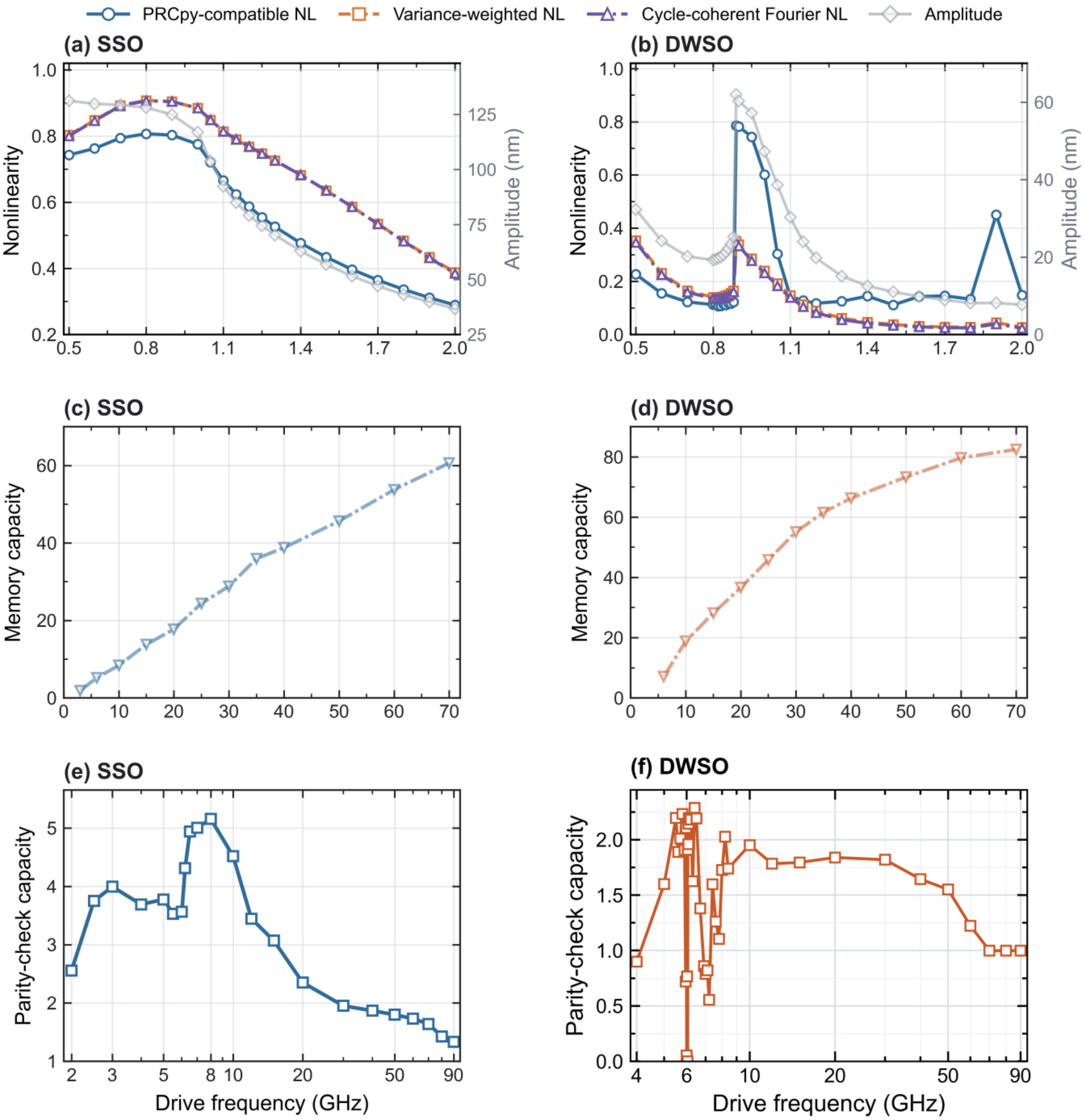

**Fig. S10** Frequency-dependent resources for the 300 K parameter set simulated at 0 K. Left and right columns show the SSO and DWSO. (a, b) Three complementary NL measures (left axes) and center half peak-to-peak amplitude (right axes) for $j_0 = 1.0 \times 10^{12}$ A m$^{-2}$, spatially uniform $K_\mathrm{u}$, 100 warm-up cycles and ten recorded cycles at 40 frames per cycle. (c, d) Linear memory capacity with a delay cutoff of $K = 100$. (e, *f*) Parity-check capacity under the matched binary-input protocol. LMC and PCC use $j_0 = 1.0 \times 10^{12}$ A m$^{-2}$ for the SSO and $7.0 \times 10^{12}$ A m$^{-2}$ for the DWSO and retain the task-specific 300 K $K_\mathrm{u}$ modulation

# S7 Finite-temperature task protocols

## S7.1 Thermal-realization and high-current controls for signal conversion

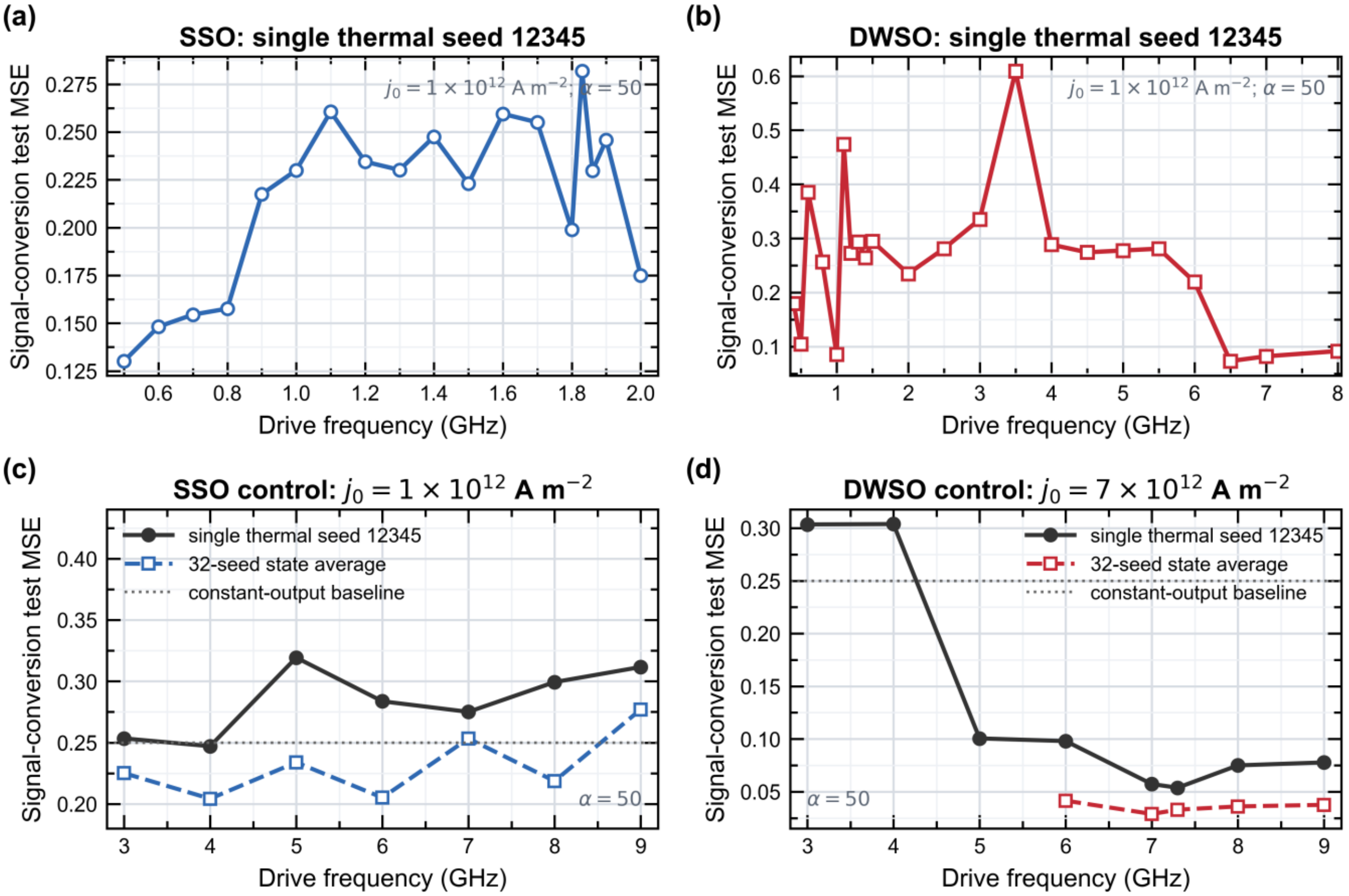

**Fig. S11** Thermal-realization and high-current controls for 300 K sine-to-square conversion. (a, b) Single thermal seed 12345 for the SSO and DWSO at $j_0 = 1.0 \times 10^{12}$ A m$^{-2}$. (c) SSO seed 12345 and 32-realization physical-state average from 3 to 9 GHz at $j_0 = 1.0 \times 10^{12}$ A m$^{-2}$. (d) DWSO seed 12345 from 3 to 9 GHz and 32-realization physical-state average from 6 to 9 GHz at $j_0 = 7.0 \times 10^{12}$ A m$^{-2}$. Every panel uses the same fixed strictly linear ridge readout with $\alpha = 50$. The dotted lines in (c, d) denote the independently calculated constant-output test MSE of 0.25

Fig. S11 combines two complementary conversion controls, all evaluated with the same fixed strictly linear ridge regularization $\alpha = 50$. This value is fixed for cross-panel comparability and is not re-optimized at each frequency. The upper row uses thermal seed 12345 and $j_0 = 1.0 \times 10^{12}$ A m$^{-2}$. The lower row compares thermal seed 12345 with the pointwise physical-state average over 32 realizations: the SSO is measured from 3 to 9 GHz at $j_0 = 1.0 \times 10^{12}$ A m$^{-2}$, whereas the DWSO uses $j_0 = 7.0 \times 10^{12}$ A m$^{-2}$ with a single-seed range of 3–9 GHz and an averaged-state range of 6–9 GHz.

## S7.2 300 K Mackey–Glass protocol

The 300 K scalar Mackey–Glass sequence obeys Eq. (S15) with $\beta = 0.2$, $\gamma = 0.1$, $n = 10$ and $\tau = 17$; by comparison, the 0 K sequence in S4.2 uses $\tau = 21$ with the same $\beta$, $\gamma$ and $n$. The 300 K campaign uses internal integration interval of 0.2 MG time units and a stored-output interval of 1 MG time unit. The reservoir state after stored output sample $n$ predicts the sample ten stored outputs later; this offset equals 10 MG time units and 50 internal integration steps. One input symbol occupies one carrier cycle. Eight phase-centered layer-0 $z$-component frames are sampled per symbol and pooled by non-overlapping $8 \times 8$ arithmetic means, giving 256 SSO features and 1024 DWSO features. The centered input and applied current are

$$d_n = 2x_n - 1, \quad J_n = J_0(1 + 0.7d_n) \tag{S22}$$

Here $J_0 = 1.0 \times 10^{12}$ A m$^{-2}$ for the SSO and $7.0 \times 10^{12}$ A m$^{-2}$ for the DWSO.

Chronological indices are training $n = 500$–2599, purge $n = 2600$–2649, validation $n = 2650$–3299, purge $n = 3300$–3349 and sealed test $n = 3350$–3999 (650 samples). Features are standardized using training rows only. A strictly linear ridge readout with an intercept is selected on the validation interval from 23 logarithmically spaced regularization values between $10^{-6}$ and $10^5$.

## S7.3 300 K NARMA10 protocol

The 300 K NARMA10 frequency sweep uses $N = 4000$ inputs with seed 20260707, values drawn uniformly from [0,0.5], relative current modulation $\varepsilon = 0.6$ and one carrier cycle per symbol. The centered input and applied current are

$$d_n = 4u_n - 1, \quad J_n = J_0(1 + 0.6d_n) \tag{S23}$$

Here $J_0 = 1.0 \times 10^{12}$ A m$^{-2}$ for the SSO and $7.0 \times 10^{12}$ A m$^{-2}$ for the DWSO. The reservoir state after symbol $n$ predicts the next NARMA10 target. Both devices use eight phase-resolved layer-0 $z$-component maps and non-overlapping $8 \times 8$ mean pooling, giving 256 SSO and 1024 DWSO features.

After a 50-symbol washout, the chronological split is training $n = 50$–2418, purge $n = 2419$–2428, validation $n = 2429$–3208, purge $n = 3209$–3218 and sealed test $n = 3219$–3998 (780 samples). Standardization uses the training set only. A strictly linear ridge readout with intercept is selected by validation NMSE from 29 values spanning $10^{-10}$–$10^4$.

## S7.4 Thermal-repeat denoising by physical-state averaging

For repeated acquisition, independently simulated thermal states are aligned at identical symbol, phase and pooled spatial coordinates and averaged before feature standardization and readout fitting. One strictly linear ridge readout is trained for every averaged physical state.

### S7.4.1 Mackey–Glass repeated-acquisition denoising

At 7.3 GHz, 256 independent DWSO layer-0 $m_z$ realizations are available as $4000 \times 1024$ feature caches. Error bars are descriptive sample standard deviations across available subset partitions; they are not confidence intervals, and no error bar is defined when only one subset exists. The strictly linear $R = 256$ readout gives a sealed-test MSE of $6.46531 \times 10^{-4}$.

### S7.4.2 NARMA10 repeated-acquisition denoising

Fig. S12 tests physical-state averaging for 300 K NARMA10 prediction. Both devices use the common NARMA10 input sequence (seed 20260707, $N = 4000$, $\varepsilon = 0.6$), one carrier cycle per symbol and the alignment in which the state after $n$ predicts $y(n + 1)$. The chronological split, training-only standardization and validation-selected linear ridge readout follow S7.3.

For the SSO at 3 GHz and $j_0 = 1.0 \times 10^{12}$ A m$^{-2}$, the measured state is layer-0 $m_z$; each $32 \times 64$ phase map is pooled to $4 \times 8$ cells, giving 32 spatial nodes per phase and 256 features per symbol. For the DWSO at 7.3 GHz and $j_0 = 7.0 \times 10^{12}$ A m$^{-2}$, layer-0 $m_z$ on the $64 \times 128$ mesh is pooled to $8 \times 16$ cells per phase, giving 128 spatial nodes per phase and 1024 features per symbol. Deterministic permutations partition the 32 SSO or 512 DWSO thermal seeds into disjoint groups at each $R$. Hollow symbols show group-level sealed-test MSE; the line shows the arithmetic mean. The SSO mean changes from 0.014 at $R = 1$ to 0.011 at $R = 32$. For the DWSO, the group mean changes from $7.9417 \times 10^{-3}$ at $R = 1$ to $3.7257 \times 10^{-3}$ at $R = 256$, where the sample s.d. across the two groups is $4.357 \times 10^{-5}$; the complete $R = 512$ average yields MSE = $3.4656 \times 10^{-3}$ and NMSE = 0.2206. The $R = 512$ MSE is 7.0% lower than the $R = 256$ group mean.

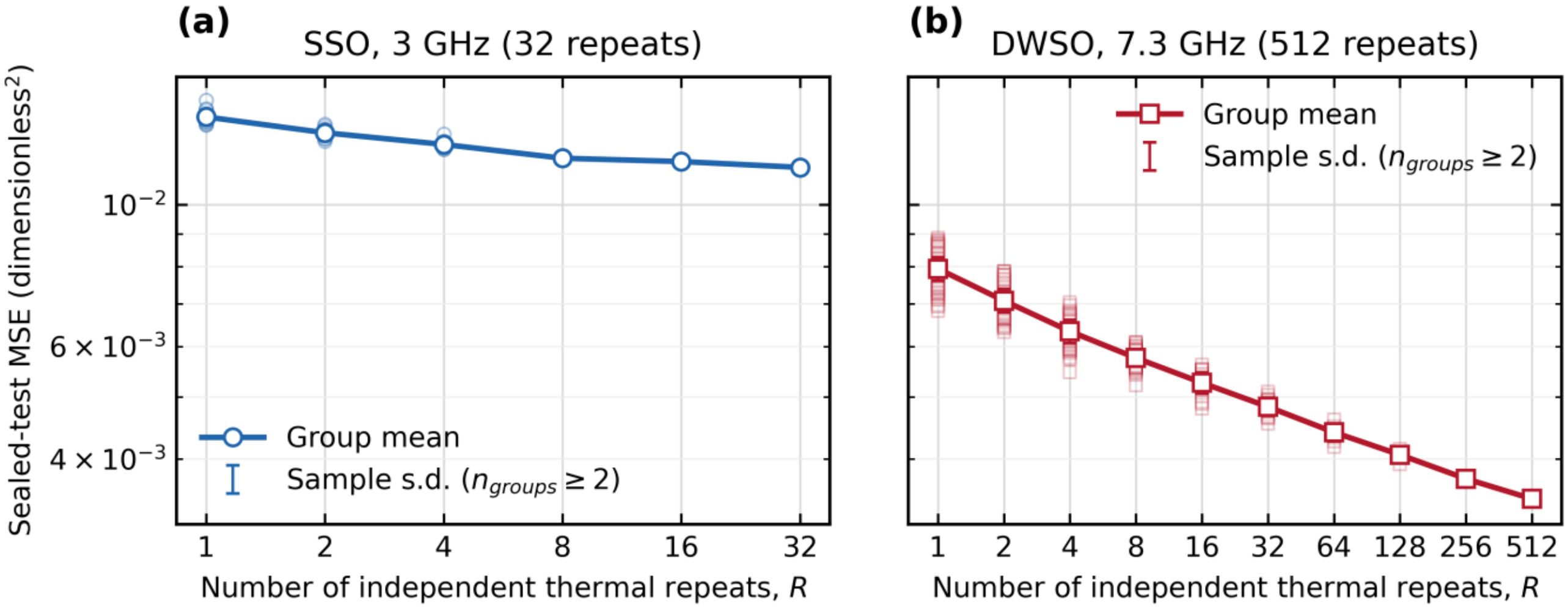

**Fig. S12** Thermal-repeat denoising of 300 K NARMA10 prediction by physical-state averaging. (a) SSO at 3 GHz using 32 independent thermal seeds and (b) DWSO at 7.3 GHz using 512 independent thermal seeds. Eight phase-resolved layer-0 $m_z$ maps per symbol are mean-pooled over non-overlapping $8 \times 8$ spatial blocks. Aligned pooled states are averaged before one linear ridge readout is trained. Hollow symbols show every disjoint group-level sealed-test MSE; symbols connected by lines show the group mean, and error bars are the sample standard deviation